\documentclass[11pt,letterpaper]{article}

\usepackage[margin=1in]{geometry}        
\usepackage{setspace}                     
\usepackage{booktabs}                      
\usepackage[T1]{fontenc}                  
\usepackage[utf8]{inputenc}               
\usepackage{lmodern} 
\usepackage{graphicx}
\usepackage{natbib}
\usepackage{authblk}
\usepackage{enumerate}
\usepackage{enumitem}

\usepackage{amsmath,amssymb,amsthm,mathtools,bbm}

\numberwithin{equation}{section}

\theoremstyle{plain}
\newtheorem{theorem}{Theorem}
\newtheorem{lemma}[theorem]{Lemma}
\newtheorem{proposition}[theorem]{Proposition}

\theoremstyle{definition}
\newtheorem{definition}{Definition}
\newtheorem{example}{Example}
\newtheorem{assumption}{Assumption}

\usepackage[ruled, linesnumbered]{algorithm2e}
\usepackage{xcolor}

\usepackage[
  colorlinks,
  linkcolor=blue,
  citecolor=blue,
  urlcolor=blue,
  breaklinks
]{hyperref}

\def\E{\mathbb{E}}
\def\P{\mathbb{P}}
\def\R{\mathbb{R}}
\def\N{\mathbb{N}}
\def\Xcal{{\mathcal{X}}}
\def\Acal{{\mathcal{A}}}
\def\Rcal{{\mathcal{R}}}
\def\Tcal{{\mathcal{T}}}

\newcommand{\bX}{\mathbf{X}}

\newcommand{\bZ}{\mathbf{Z}}
\newcommand{\bQ}{\mathbf{Q}}
\newcommand{\bt}{\mathbf{t}}
\newcommand{\bxi}{\boldsymbol{\xi}}
\newcommand{\br}{\mathbf{r}}

\newcommand{\bw}{\mathbf{w}}
\newcommand{\bu}{\mathbf{u}}
\newcommand{\bS}{\mathbf{S}}

\def\Ccal{\mathcal{C}}
\def\Pcal{\mathcal{P}}

\newcommand{\One}[1]{{\mathbbm{1}}\left\{{#1}\right\}}

\def\conch{{\textsc{CONCH}}}

\usepackage{tikz}
\usetikzlibrary{patterns,arrows.meta}
\usepackage{float}

\definecolor{cpTeal}{HTML}{278674}
\definecolor{cpPurple}{HTML}{795694}
\definecolor{cpOrange}{HTML}{C47C35}
\definecolor{cpRed}{HTML}{B64D60}
\definecolor{cpBlue}{HTML}{4875AC}

\newcommand{\cpReportTrace}{%
    \draw[black!65,-{Stealth[length=2.2pt]},line width=0.45pt]
        (0,1.85) -- (31,1.85)
        node[right,inner sep=1pt] {$t$};
    \draw[black!65,-{Stealth[length=2.2pt]},line width=0.45pt]
        (0,1.85) -- (0,3.13)
        node[above,inner sep=1pt] {$X_t$};

    \foreach \x/\lab in {10/\xi_1,20/\xi_2} {
        \draw[densely dashed,black!55,line width=0.45pt]
            (\x,1.85) -- (\x,3.08);
        \node[below=2pt,inner sep=1pt]
            at (\x,1.85) {$\lab$};
    }

    \draw[black!35,line width=0.45pt]
        (9.5,2.28) -- (10.5,2.79)
        (19.5,2.87) -- (20.5,2.31);

    \draw[cpTeal,line width=0.65pt]
        plot[mark=*,mark size=1pt] coordinates {
        (0.5,2.17) (1.5,2.11) (2.5,2.28) (3.5,2.06)
        (4.5,2.21) (5.5,2.15) (6.5,2.31) (7.5,2.19)
        (8.5,2.35) (9.5,2.28)};

    \draw[cpPurple,line width=0.65pt]
        plot[mark=*,mark size=1pt] coordinates {
        (10.5,2.79) (11.5,2.73) (12.5,2.88) (13.5,2.68)
        (14.5,2.78) (15.5,2.99) (16.5,2.81) (17.5,2.72)
        (18.5,2.94) (19.5,2.87)};

    \draw[cpOrange,line width=0.65pt]
        plot[mark=*,mark size=1pt] coordinates {
        (20.5,2.31) (21.5,2.22) (22.5,2.13) (23.5,2.28)
        (24.5,2.35) (25.5,2.17) (26.5,2.30) (27.5,2.39)
        (28.5,2.23) (29.5,2.12)};
}

\usepackage[nameinlink,noabbrev]{cleveref}
\crefname{assumption}{assumption}{assumptions}

\newcommand{\papertitle}{A decision-theoretic treatment of changepoint analysis}
\newcommand{\paperauthorA}{Rohan Hore}
\newcommand{\paperauthorB}{Aaditya Ramdas}
\newcommand{\affilOne}{Department of Statistics, Stanford University}

\newcommand{\corrEmail}{rhore@stanford.edu}
\newcommand{\keywordslist}{Changepoint analysis, changepoint localization, decision theory, multiple testing, e-values, e-closure, distribution-free inference, segmentation, change profiles}

\title{\papertitle}

\author{\paperauthorA\thanks{Corresponding author: \corrEmail}
}
\author{\paperauthorB}
\affil{\affilOne}

\date{\today}

\newcommand{\paperabstract}[1]{%
  \begin{abstract}
    #1
  \end{abstract}
}
\newcommand{\paperkeywords}[1]{%
  \vspace{0.5em}
  \noindent\textbf{Keywords: } #1
}

\begin{document}
\maketitle
\paperabstract{
Given an ordered sequence of observations, one can make inferences about the underlying changepoint structure in several ways. For instance, depending on the downstream objectives, one may be interested in identifying regions with changes, segmenting the timeline into different phases, or quantifying the plausibility of a change at each time point. These inferential targets are not interchangeable and have largely been studied separately in the existing literature. In this work, we unify them through a common decision-theoretic framework in which, given an action space and a reporting rule, we may take one or more actions or abstain altogether, subject to the reporting rule. The resulting report must satisfy the desired statistical guarantee: given a distributional family and a loss function, the risk of the report must be at most a prespecified threshold uniformly over the distributional family.

We first give an equivalent formulation of this decision-theoretic framework from a multiple testing perspective and then develop a generalized e-closure principle for constructing reports with finite-sample risk guarantees. We demonstrate the scope of our framework and the associated statistical guarantees through three inferential tasks, namely (1) reporting regions with certificates of the presence of changes within them, (2) reporting a segmentation with a certificate of how well it approximates the true data-generating distribution, and (3) constructing change profiles with guarantees on their alignment with the true changepoints. We illustrate the practicality of our approach through extensive experiments on simulated and real data, including sequences of images and texts.
}

\paperkeywords{\keywordslist}

\section{Introduction}\label{sec:intro}

We study the problem of localizing distributional changes in an ordered sequence of observations. Suppose that for some $n\in\N$, we observe a sequence $\bX:=(X_1,\ldots,X_n)$ of $\Xcal$-valued random variables that are independent with $K\in\{0,\ldots,n-1\}$ distributional changes occurring at unknown integer locations
\[
\xi_0:=0<\xi_1<\cdots<\xi_K<\xi_{K+1}:=n.
\]
Therefore, the marginal distribution is constant within each segment and differs between adjacent segments. Let $P$ be the unknown joint distribution of $\bX$, 
and write $\bxi=(\xi_1,\ldots,\xi_K)$ to denote the true changepoint configuration. Unless stated otherwise, we assume that both the changepoint configuration $\bxi$ and the number of changes $K$ are unknown. We write $[m]:=\{1,\ldots,m\}$ for positive integers $m$, and $\Tcal$ for the set of feasible changepoint configurations. Here $\Xcal$ may be any measurable space, so the observations may be images, texts, or other structured objects. Our goal is to make statistically valid inferences about $\bxi$ based on the observed data $\bX$.

Changepoint analysis has a long history in the statistical literature, dating back to the early works of \cite{page1954continuous} and \cite{quandt1958estimation}. There are several ways to draw conclusions on the locations of these changes. For instance, one may wish to identify small regions of the timeline that each contain a change, report a segmentation that closely recovers the distinct phases of the underlying system, or assign a score to each time point that quantifies the plausibility of a change at that point. In this work, we refer to these conclusions as \emph{changepoint reports}, each with its own interpretation and relevance in applications. However, in existing works, these different reporting goals typically require very different approaches to establish the accompanying statistical guarantees. This motivates us to develop a unified framework that accommodates these different changepoint reporting problems, which we formalize below.

\subsection{A three-component framework for changepoint reports}
\label{sec:general_framework}

A changepoint report is often only the first step in a broader decision-making process: with a sufficiently precise estimate of the change locations, one may investigate their underlying causes and, if necessary, intervene in the system. For instance, localizing changes can help investigate the root causes of breakdowns in an industrial system~\citep{amiri2012change}, assess the effects of public policy interventions on epidemic spread~\citep{dehning2020inferring}, and calibrate historical climate records~\citep{menne2009homogenization}.

In this work, we refer to the person pursuing these broader objectives as the \emph{practitioner}, who formulates the decision-making problem and specifies the rules governing it. An \emph{analyst} then uses the observed data $\bX$ to give a changepoint report subject to these rules. The analyst's report can subsequently help the practitioner with further investigations.

Our framework concerns the initial stage of this decision-making process, namely the analyst's actions. There are three key components in this framework:
\begin{enumerate}
    \item \textbf{Action space:} The practitioner specifies an action space $\Acal$, and the analyst may take one or more actions from $\Acal$. Each action makes an assertion about the changepoint configuration $\bxi$ and occasionally about the underlying distribution $P$. We write $a$ to denote a single action from $\Acal$ and $A$ for any collection of actions.

    \item \textbf{Reporting rule:} The practitioner further specifies $\Rcal\subseteq 2^{\Acal}$ to encode which actions can and cannot be taken together; we refer to this as a reporting rule. Unless stated otherwise, we assume that $\emptyset\in\Rcal$, so that the analyst may abstain, i.e., refrain from taking any action.

    \item \textbf{Distributional family:} Finally, for each feasible changepoint configuration $\bt$, the practitioner specifies a collection $\Pcal_{\bt}$ of possible distributions of $\bX$ that are feasible at that configuration. The statistical guarantee for the analyst's report must hold for every configuration $\bxi$ and every distribution $P\in \Pcal_{\bxi}$.
\end{enumerate}

\noindent
For any changepoint configuration $\bxi$, we define the relation $a\simeq_P \bxi$ to denote that action $a$ makes a correct assertion about the changepoint configuration $\bxi$ when the true distribution of $\bX$ is $P$. In particular, the collection of all actions making false assertions under configuration $\bxi$ and distribution $P$ is given by
\begin{equation}\label{eq:null_assertions}
    N(\bxi;P):=\{a\in\Acal:a\not\simeq_P \bxi\}.
\end{equation}
In a report $R\in\Rcal$, the actions making false assertions are exactly those in $R\cap N(\bxi;P)$. Naturally, we would want the analyst to make as few false assertions as possible; however, the practitioner does not know the set $N(\bxi;P)$.

The practitioner therefore defines a loss function $\ell:\Rcal\times 2^{\Acal}\to[0,\infty)$. For any hypothetical collection of false assertions $N\subseteq\Acal$, the analyst incurs loss $\ell(R,N)$ for issuing report $R$. Whenever $\emptyset\in \Rcal$, we assume that $\ell(\emptyset,N)=0$ for every $N\subseteq\Acal$, so that abstention incurs no penalty. Given $\tau\in(0,\infty)$, the practitioner asks the analyst to return a report $\widehat R_\tau\in\Rcal$ with risk control, i.e., satisfying
\begin{equation}\label{eq:goal}
 \sup_{\bxi\in\Tcal}\ \sup_{P\in\Pcal_{\bxi}}
 \E_{\bX\sim P}\bigl[\ell(\widehat R_\tau,N(\bxi;P))\bigr]\le\tau.
\end{equation}
In words, the expected loss of the analyst's report, evaluated against the unknown collection of all false assertions, must be at most $\tau$ for every changepoint configuration and every distribution in its specified family. 

A few examples of the loss function $\ell$ are as follows:
\begin{itemize}
    \item \textbf{Family-wise error:} We may take $\ell_{\rm FWE}(R,N):=\max_{a\in R}\One{a\in N}$, which records whether any reported action makes an incorrect assertion (with the maximum over the empty report defined as zero). The corresponding risk control in~\eqref{eq:goal} then reduces to family-wise error rate (FWER) control.
    \item \textbf{False discovery proportion:} For finite reports, we may take $\ell_{\rm FDP}(R,N):=\frac{|R\cap N|}{\max(|R|,1)}$, which gives the proportion of incorrect assertions in $R$. The corresponding risk control in~\eqref{eq:goal} then reduces to false discovery rate (FDR) control.
    
    \item \textbf{Distance from correct assertions:}
    Suppose we are given a bounded function $d:\Acal\times\Acal\to[0,M]$ for some $M>0$, where $d(a,a)=0$ for any $a\in \Acal$. We write $d(a,B):=\inf_{b\in B}d(a,b)$ to denote the distance from an action $a$ to a nonempty set $B$, and set $d(a,\emptyset):=M$. Then, we may consider the loss $\ell_{\rm dist}(R,N):=\sup_{a\in R}d(a,\Acal\setminus N)$, interpreted as the maximum distance of any reported action to the set of correct assertions $\Acal\setminus N$. Similar to FWE loss, we set the loss to zero when $R=\emptyset$.
    
\end{itemize}

\subsection{Three examples of changepoint reports}
\label{sec:example_change_regions}

\begin{figure}[t]
\centering
\begin{tikzpicture}[
    x=0.145cm,y=1cm,font=\footnotesize,
    line cap=round,line join=round
]

    \draw[black!35,line width=0.4pt]
        (-0.45cm,-0.43cm) rectangle (15.95cm,4.75cm);

    \foreach \p in {4.90,10.25} {
        \draw[black!18,line width=0.55pt]
            (\p cm,-0.25cm) -- (\p cm,3.95cm);
    }

    \begin{scope}

        \node[font=\small\bfseries] at (15,3.86)
            {(1) Change regions};

        \cpReportTrace

        \foreach \s/\u/\lab in {
            4.5/12.5/{[s_1,t_1]},
            17.5/28.5/{[s_3,t_3]}} {

            \draw[cpTeal,line width=1.1pt]
                (\s,0.78) -- (\u,0.78);

            \draw[cpTeal,line width=0.9pt]
                (\s,0.70) -- (\s,0.86)
                (\u,0.70) -- (\u,0.86);

            \node[above=1pt,inner sep=0.7pt,text=cpTeal]
                at ({(\s+\u)/2},0.86) {$\lab$};
        }

        \draw[cpRed,line width=1.1pt]
            (11.5,0.43) -- (18.5,0.43);

        \draw[cpRed,line width=0.9pt]
            (11.5,0.35) -- (11.5,0.51)
            (18.5,0.35) -- (18.5,0.51);

        \node[below=2pt,inner sep=1pt,text=cpRed]
            at (15,0.35) {$[s_2,t_2]$};

    \end{scope}

    \begin{scope}[xshift=5.35cm]

        \node[font=\small\bfseries] at (15,3.86)
            {(2) Segmentation};

        \cpReportTrace

        \foreach \s/\u/\pat in {
            0/9/{vertical lines},
            9/19/{north east lines},
            19/25/{crosshatch},
            25/30/{dots}} {

            \draw[
                cpBlue,
                line width=0.45pt,
                rounded corners=1.5pt,
                pattern=\pat,
                pattern color=cpBlue!70
            ]
                (\s,0.56) rectangle (\u,0.78);
        }

        \foreach \x/\lab in {9/t_1,19/t_2,25/t_3} {

            \draw[cpBlue,line width=0.7pt]
                (\x,0.50) -- (\x,0.74);

            \node[below=2pt,text=cpBlue]
                at (\x,0.50) {$\lab$};
        }

        \node[below=2pt] at (0,0.50) {$0$};
        \node[below=2pt] at (30,0.50) {$n$};

    \end{scope}

    \begin{scope}[xshift=10.8cm]

        \node[font=\small\bfseries] at (15,3.86)
            {(3) Change profile};

        \cpReportTrace

        \draw[black!65,-{Stealth[length=2.2pt]},line width=0.45pt]
            (0,0.15) -- (31,0.15)
            node[right,inner sep=1pt] {$t$};

        \draw[black!65,-{Stealth[length=2.2pt]},line width=0.45pt]
            (0,0.15) -- (0,1.25)
            node[above,inner sep=1pt] {$w_t$};

        \foreach \x/\lab in {10/\xi_1,20/\xi_2} {

            \draw[densely dashed,black!55,line width=0.45pt]
                (\x,0.15) -- (\x,1.17);

            \node[below=2pt] at (\x,0.15) {$\lab$};
        }

        \draw[
            cpBlue,
            line width=1.05pt,
            smooth,
            samples=120,
            domain=1:29
        ]
            plot (\x,{0.23
                +0.78*exp(-((\x-10)^2)/3.8)
                +0.78*exp(-((\x-20)^2)/3.8)
                +0.27*exp(-((\x-26)^2)/2.8)});

    \end{scope}

\end{tikzpicture}
\caption{Illustration of three changepoint reports. The observed sequence, shown at the top of each panel, undergoes two distributional changes at $\xi_1$ and $\xi_2$, as indicated by the changes in color between segments. In the left panel, we report three intervals $[s_1,t_1]$, $[s_2,t_2]$, and $[s_3,t_3]$, asserting that each contains a change, but only $[s_1,t_1]$ and $[s_3,t_3]$ actually contain a change. In the middle panel, we report a segmentation of the timeline $(t_1,t_2,t_3)$ into four segments, asserting that it approximates the true data-generating process at a practitioner-specified resolution. Finally, in the right panel, we report a change profile to quantify the plausibility of a change at each time point. While the first two large peaks accurately signal changes at $\xi_1$ and $\xi_2$, the smaller third peak assigns mass away from the true changepoints.}
\label{fig:three_reports}
\end{figure}
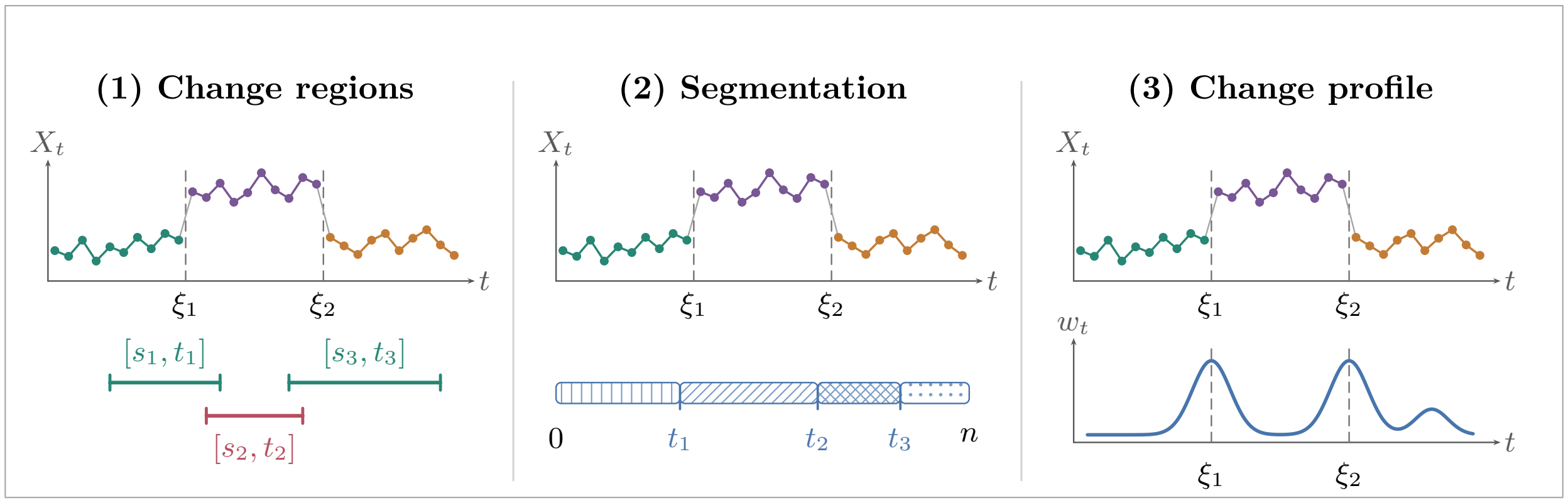

In this subsection, we give three concrete examples of changepoint reports that illustrate different inferential targets in changepoint analysis, each of which can be formulated within our general framework from Section~\ref{sec:general_framework}.

\begin{example}[Change-region localization]\label{task:change_regions}
Suppose the practitioner asks the analyst to identify and report a collection of possibly overlapping regions of the timeline, each asserting the presence of a change within that region. In particular, the action space is
\begin{equation}\label{eq:spaces_change_region}
\Acal:=\bigl\{[s,t]:s,t\in\{1,\ldots,n-1\},\ t\ge s\bigr\},
\end{equation}
where $[s,t]$ denotes the collection $\{s,\ldots,t\}$. We refer to each such interval as a \emph{window}. The practitioner also specifies a reporting family $\Rcal\subseteq 2^{\Acal}$ to determine the allowable reports. For example, the practitioner may require the analyst to report only disjoint windows, which can be encoded in $\Rcal$. Accordingly, the assertion made by a window $W=[s,t]$ is given by
\begin{equation}\label{eq:assertion_change_region}
    W\simeq_P \bxi
\quad\Longleftrightarrow\quad
\text{there exists }k\in\{1,\ldots,K\}
\text{ such that }s\le\xi_k\le t.
\end{equation}
A reported window $[s,t]$ makes a false assertion when the observation block $(X_s,\ldots,X_{t+1})$ lies entirely within one true segment. In particular, the report makes no additional assertion about the exact location or number of changes within a reported region, or about changes outside the reported regions.
\end{example}

\begin{example}[Segmentation]\label{task:segmentation}
The next example concerns the task of segmentation: the analyst is asked to divide the timeline into consecutive segments, indicating different phases of the process being monitored. In particular, here the action space is $\Acal=\Tcal$, where
\begin{equation}\label{eq:spaces_segmentation}
    \Tcal:=\bigcup_{k=1}^{n-1}
\Bigl\{(t_1,\ldots,t_k)\in\{0,\ldots,n\}^k:
0<t_1<\cdots<t_k<n\Bigr\}\cup \{\emptyset\}
\end{equation}
collects all possible segmentations; here the action $\emptyset$ signifies the no-change segmentation. Given additional knowledge about the underlying changepoint configuration, the practitioner may specify a suitable subset of $\Tcal$ as $\Acal$; for instance, when there is a single changepoint, we can set $\Acal=[n-1]$. We report either one segmentation or abstain, so the family of allowable reports is $\Rcal=\{\emptyset\}\cup\bigl\{\{a\}:a\in\Acal\bigr\}$. Moreover, here, given a prespecified tolerance $\varepsilon>0$, a reported segmentation $\bt=(t_1,\ldots,t_k)$ makes the assertion
\begin{equation}\label{eq:assertion_segmentation}
    \bt\simeq_P \bxi
\quad\Longleftrightarrow\quad
\inf_{P'\in\Pcal_{\bt}}\mathrm{KL}(P\,\|\,P')\le n\cdot\varepsilon,
\end{equation}
where $\mathrm{KL}(P\,\|\,Q)$ denotes the Kullback--Leibler divergence between distributions $P$ and $Q$. In words, reporting $\bt$ asserts that the changepoint configuration $\bt$ can explain the true distribution $P$ at the practitioner-specified resolution.
\end{example}

\begin{example}[Change profile]\label{task:change_profile}
Let $n\ge 2$ and suppose we want to assign each candidate changepoint $t\in[n-1]$ a score measuring the relative plausibility of a change at time point $t$. In particular, we take the action space to be
\begin{equation}\label{eq:spaces_change_profile}
\Acal=\left\{\bw=(w_1,\ldots,w_{n-1}):
w_i\ge0\text{ for }i\in[n-1],\quad
\sum_{i=1}^{n-1}w_i=1\right\}.
\end{equation}
We refer to each such probability vector as a \emph{change profile}. The uniform change profile $\bw_0:=(\frac{1}{n-1},\ldots,\frac{1}{n-1})$ gives equal weight to each time point and may be used as a visual representation of abstention. The analyst reports exactly one change profile, so we take $\Rcal=\bigl\{\{\bw\}:\bw\in\Acal\bigr\}$, where reporting $\bw_0$ represents abstention.

The goal of a change profile is to approximate the true changepoint configuration $\bxi$. For a given $h\in[n-1]$ and $\varepsilon\in(0,1)$, the assertion made by an action $a=\bw$ is
\begin{equation}\label{eq:assertion_change_profile}
\bw\simeq_P \bxi
\quad\Longleftrightarrow \bw=\bw_0\quad\text{or}\quad
\sum_{\substack{j\in[n-1]:\\ \min_{k\in [K]} |j-\xi_k|> h}}\!\!\!w_j
\le\varepsilon.
\end{equation}
In words, any nonuniform change profile $\bw$ must put at most $\varepsilon$ mass outside the union of the $h$-neighborhoods of the true changepoints. Throughout, we take the minimum over an empty collection to be $+\infty$, including when $K=0$.
\end{example}

\subsection{Related work}\label{sec:related_work}

Retrospective changepoint analysis has a long history in statistics and signal processing; see \citet{truong2020selective,duggins2010parametric,niu2016multiple} for detailed reviews of the literature. Although many forms of changepoint reports have appeared in this literature, they have mostly been studied as distinct inferential objectives. Below, we give a non-exhaustive review of these problems from the perspective of the three-component framework in Section~\ref{sec:general_framework}.

\medskip
\noindent\textbf{(a)~Change detection:}
The simplest decision-making problem is a binary detection problem, where the action space is $\Acal=\{0,1\}$, with $1$ asserting the presence of a change, and one can report only a singleton action. Starting with detection of a single change in \citep{page1955test,pettitt1979non}, there have been subsequent extensions to multiple changes and general observational spaces \citep{aly2003tests,chu2019asymptotic}. There is a rich parallel literature \citep{ross2012two,vovk2003testing,volkhonskiy2017inductive,shin2022detectors} in sequential settings, where the objective is to detect changes as soon as possible.

\medskip
\noindent\textbf{(b)~Change-region localization:}
A more informative conclusion about change locations is a collection of small intervals, each potentially containing a change. This can be viewed through our framework by taking $\Acal=\{[s,t]:1\le s\le t\le n-1\}$ and $\Rcal\subseteq 2^\Acal$, where reporting $[s,t]$ is interpreted as asserting the presence of a change in that interval. \citet{jang2024fast} and \citet{davis2026optimal} studied this reporting task and developed methods that control the FWER and FDR, respectively, for the reported windows in a distribution-free setting.

\medskip
\noindent\textbf{(c)~Segmentation:}
Another common changepoint reporting task is to give a segmentation of the timeline into distinct phases; here,
$\Acal=\Tcal$, and a single action can be interpreted as an estimate of the true change locations $\bxi$. Starting with estimation of a single changepoint in regression models \citep{quandt1958estimation}, segmentation has been studied in models with multiple structural changes \citep{bai1998estimating,bai2003computation}, mean changes \citep{fryzlewicz2014wild,anastasiou2022detecting}, and more general distributional changes \citep{arlot2019kernel,londschien2023random}.

\medskip
\noindent\textbf{(d)~Changepoint count estimation:}
The number of changepoints, $K$, is itself an important inferential target. Taking $\Acal=\{0,\ldots,n-1\}$, a singleton action from $\Acal$ can be interpreted as an estimate or lower bound on $K$, and a collection of actions can be used to construct a confidence set for $K$. While \citet{yao1988estimating} estimates $K$ using the Schwarz criterion, other approaches in \citep{lavielle2005using,killick2012optimal,harchaoui2010multiple} estimate the count jointly with $\bxi$. More recently, \citet{hore2026clocc} introduced \textsc{CLOCC} to give a distribution-free lower bound on $K$ with finite-sample validity.

\medskip
\noindent\textbf{(e)~Confidence sets for changepoints:}
Often, in addition to providing an estimate of $\bxi$, we want to quantify the uncertainty in that estimate. To that end, we may take $\Acal=\Tcal$ to construct a confidence set for $\bxi$; see Appendix~\ref{app:confidence_set} for more details. In regression models, \citet{kim1989likelihood} developed confidence regions for a single changepoint, while \citet{fang2020segmentation, cho2022bootstrap} studied more general settings and multiple changes. More recently, building on conformal inference, \citet{dandapanthula2025conformal} and \citet{hore2026conformal} introduced MCP localization and \conch{}, respectively, which construct finite-sample distribution-free confidence sets for a single changepoint.

\medskip
\noindent\textbf{(f)~Earliest-changing stream identification:}
Given $M$ possibly interacting data streams, each with $n$ observations, the task is often to identify the stream with the earliest change. Here, the action space is $\Acal=[M]$, where a singleton action may be interpreted as an estimate. In this direction, \citet{hore2026distribution} introduced \textsc{CROC} to give distribution-free confidence sets for the earliest-changing stream, and, more recently, \citet{yu2026conformal} extended this approach to corrupted observations.

\subsection{Our contributions}\label{sec:contributions}
A key contribution of this work is the three-component decision-theoretic framework introduced in Section~\ref{sec:general_framework}, which provides a common formulation for a broad variety of changepoint reporting tasks. More importantly, it incorporates the desired statistical guarantees into the framework itself. This formulation differs from the conventional treatment of changepoint reporting tasks in the literature. For example, while constructing a segmentation of the timeline is a classical problem, establishing theoretical guarantees typically involves a separate analysis of the segmentation algorithm. In contrast, within our framework, the practitioner can directly request a segmentation with a desired statistical guarantee, and the analyst provides such a segmentation whenever feasible.

In Section~\ref{sec:eclosure_recipe}, we show that the changepoint reporting problem can be formulated equivalently as a multiple testing problem. We then develop a general recipe to construct reports with valid statistical guarantees based on an appropriate generalization of the e-closure principle from \cite{xu2025bringing}. This generalization deals with general action spaces and general loss functions.

The remainder of the paper demonstrates the scope of this unified recipe through the three changepoint reporting tasks introduced earlier.
\begin{itemize}
    \item First, in Section~\ref{sec:change_regions}, we revisit \Cref{task:change_regions} and develop a method for change-region localization in a Gaussian mean-change setting. For clarity of exposition, we focus on the Gaussian setting in the main text and defer a distribution-free treatment for the same task to Appendix~\ref{app:df_change_regions}.

    \item Next, in Section~\ref{sec:segmentation_quality}, we revisit \Cref{task:segmentation} and develop a method for reporting a segmentation with a quality certificate, measured in terms of how well the reported segmentation approximates the true data-generating distribution in KL divergence.

    \item Finally, in Section~\ref{sec:change_profiles}, we revisit \Cref{task:change_profile} and develop a method for certifying the alignment of a reported change profile with the true changepoint configuration in a completely distribution-free setting.
\end{itemize}

For each of these tasks, we provide explicit e-value constructions and efficient methods for computing the corresponding e-closure certificates, and evaluate the performance of the proposed methods through numerical experiments.
\section{A unified recipe for valid changepoint reports}\label{sec:eclosure_recipe}

In this section, we give a theoretically grounded method for constructing changepoint reports that achieve the risk control in~\eqref{eq:goal} for any given loss function and any practitioner-specified action space $\Acal$, reporting rule $\Rcal$, and distributional family $\Pcal$. We first show that changepoint reporting can be reduced to a multiple testing problem and then use the e-closure principle from \citet{xu2025bringing} to develop an algorithm for constructing valid changepoint reports.

\subsection{Certifying reports via e-closure}
\label{subsec:eclosure_certificates}

Since each action makes an assertion about $\bxi$, we can associate each $a\in\Acal$ with a null hypothesis
\[
H_a:a\not\simeq_P \bxi,
\]
i.e., the assertion made by action $a$ is incorrect. Thus, we have a collection of hypotheses $\{H_a:a\in\Acal\}$, of which the hypotheses in the unknown subset $\{H_a:a\in N(\bxi;P)\}$ are true nulls. As a consequence, the task of changepoint reporting can be viewed as a multiple testing problem, where the analyst gathers evidence against these hypotheses and uses this evidence to determine which actions can be taken to attain the required risk control in~\eqref{eq:goal}.

Since multiple actions can be taken together, we construct evidence against intersections of multiple hypotheses. In particular, for each $A\subseteq\Acal$, write $H_A:=\bigcap_{a\in A}H_a$ to denote the corresponding intersection null hypothesis. Suppose we have a collection of e-values $\{E_A:A\subseteq\Acal\}$ such that, for each $A\subseteq\Acal$, $E_A$ is a valid e-value for $H_A$: that is, $E_A$ is a nonnegative random variable with mean bounded by $1$ under the null $H_A$, i.e.,
\begin{equation}\label{eq:evalue}
 \E_{\bX\sim P}[E_A]\le 1
 \quad\text{whenever }P\in\mathcal{P}_{\bxi}
 \text{ and }A\subseteq N(\bxi;P).
\end{equation}
For a more comprehensive introduction to e-values and their use in modern hypothesis testing problems, we refer the reader to \citet{ramdas2025hypothesis}. We also clarify that the e-values need not be independent across $A\subseteq\Acal$; in particular, e-values for different intersection hypotheses may use shared information and therefore be dependent.

With this collection of e-values, we employ the e-closure principle from \citet{xu2025bringing}. Since its introduction, the e-closure principle has been found useful in many other problems, including resource allocation \citep{chugg2026strategic} and conformal risk control \citep{bai2026uniform}. For our changepoint reporting task, we use e-closure to define the following certificate of a report.

\begin{definition}
\label{def:closure}
Given a collection of e-values $E=(E_A:A\subseteq\Acal)$, a loss function $\ell$, and a threshold $\tau>0$, define the collection of reports with an e-closure certificate as
\begin{equation}\label{eq:closure}
 \Rcal_\tau(\ell,E)=
 \Bigl\{R\in\Rcal:\ell(R,A)\le\tau E_A
 \text{ for every }A\subseteq\Acal\Bigr\}.
\end{equation}
\end{definition}

Any measurable report chosen from this family of certified reports has the desired risk control, as we formally record below.

\begin{theorem}[Risk control]\label{thm:closure}
Fix $\tau\in(0,\infty)$. Consider a collection of nonnegative random variables $E=(E_A:A\subseteq\Acal)$ such that~\eqref{eq:evalue} holds for every $A\subseteq\Acal$. Any measurable report $\widehat R\in\Rcal_\tau(\ell,E)$ almost surely obeys
\[
 \sup_{\bxi\in\Tcal}\ \sup_{P\in\mathcal P_{\bxi}}
 \E_P\bigl[\ell(\widehat R,N(\bxi;P))\bigr]\le\tau.
\]
\end{theorem}

\begin{proof}
    Fix any changepoint configuration $\bxi\in\Tcal$ and a distribution $P\in\mathcal{P}_{\bxi}$.
    The e-closure certificate~\eqref{eq:closure} guarantees that for any report $\widehat R\in\Rcal_\tau(\ell,E)$, we have
    \[
        \ell(\widehat R,N(\bxi;P))\le\tau E_{N(\bxi;P)}.
    \]
    Since, by definition, $a\not\simeq_P\bxi$ for every $a\in N(\bxi;P)$, the intersection null $H_{N(\bxi;P)}$ is true. Consequently, taking expectations and recalling that $E_{N(\bxi;P)}$ is a valid e-value, we obtain
    \[
    \E_P[\ell(\widehat R,N(\bxi;P))]\le\tau,
    \]
    as required.
\end{proof}

An important feature of the e-closure certificate is that the desired error control holds regardless of which report $\widehat R$ satisfying~\eqref{eq:closure} the analyst chooses. Thus, the analyst may choose a secondary objective (for instance, maximizing the number of actions taken) and optimize it over the collection of certified reports to obtain the final report.

\subsection{Intersection e-values from likelihood ratios}
\label{subsec:likelihood_evalues}

Suppose that there is a parametric family $\{P_\theta:\theta\in\Theta\}$ for the distribution of $\bX$, and for every $\bt\in\Tcal$, there exists $\Theta_{\bt}\subseteq\Theta$ such that $\Theta_{\bt}$ collects all the parameter values compatible with the changepoint configuration $\bt$. We also assume that there is a common dominating measure $\lambda$ on $\Xcal^n$, so that each $P_\theta$ has a density $f_\theta$ with respect to $\lambda$. 

Following the ideas in~\citet{wasserman2020universal}, we now give a generic construction of intersection e-values in this parametric setting. First, we define
\[
N^\star(A)=
\Bigl\{\theta\in\Theta:
\text{there exists~}\bxi\in\Tcal
\text{ such that }\theta\in\Theta_{\bxi}
\text{ and }a\not\simeq_{P_\theta}\bxi
\text{ for all }a\in A
\Bigr\},
\]
i.e., the set of all parameters compatible with a changepoint configuration under which every action in $A$ is deemed incorrect. Therefore, testing $H_A$ reduces to the testing problem
\[
H_0:\theta\in N^\star(A)
\qquad\text{vs.}\qquad
H_1:\theta\notin N^\star(A).
\]

Now, we adopt the interlaced sample splitting approach from~\citet[Section~3.3]{hore2026conformal} and then use cross-fitting. We split the timeline into observations at odd and even indices, denoted by $\bX_{\rm odd}$ and $\bX_{\rm even}$, respectively. We then use the odd indices to fit an unrestricted model, for example by maximum likelihood when an MLE exists, and evaluate the supremum of the likelihood over $N^\star(A)$ on the even indices. Formally, we compute
\[
f_{\hat\theta_{\rm odd}}(\bX_{\rm odd})
=
\sup_{\theta\in\Theta}f_\theta(\bX_{\rm odd}),
\qquad
L_{A,\rm even}(\bX_{\rm even})
:=
\sup_{\theta\in N^\star(A)}f_\theta(\bX_{\rm even}),
\]
where, with a slight abuse of notation, we write $f_\theta$ for the corresponding marginal densities of both subsequences. We then evaluate the unrestricted fit from the odd indices on the even indices, and define the e-value
\[
E_{A,\rm odd}(\bX)
=
\frac{f_{\hat\theta_{\rm odd}}(\bX_{\rm even})}
{L_{A,\rm even}(\bX_{\rm even})}.
\]
One can verify that $E_{A,\rm odd}(\bX)$ is an e-value for $H_A$, conditional on the odd-indexed observations.
Finally, we swap the roles of the odd and even indices to similarly define $E_{A,\rm even}$, and take their average as the e-value $E_A$ for the null $H_A$. Thus,
\begin{equation}\label{eq:parametric_e_values}
E_A(\bX):=
\frac{E_{A,\rm odd}(\bX)+E_{A,\rm even}(\bX)}{2},
\end{equation}
where $\hat\theta_{\rm even}$ and $L_{A,\rm odd}$ are defined analogously by swapping the two splits. Throughout, we adopt the conventions that $\sup\emptyset=0$, $0/0=0$, and $c/0=\infty$ for $c>0$. By \citet[Theorem~1]{wasserman2020universal}, each of $E_{A,\rm odd}$ and $E_{A,\rm even}$ is an e-value under $H_A$, and so is $E_A$.

While the set $N^\star(A)$ may initially appear difficult to optimize over, in many examples it admits a simple characterization and the e-values can be computed efficiently.

A particularly useful and widely studied changepoint model is the Gaussian mean-shift model: suppose $\bX=(X_1,\ldots,X_n)$ is a real-valued sequence with independent coordinates, and for each $i\in[n]$,
\begin{equation}\label{model:gaussian_mean_shift}
\begin{aligned}
    X_i=m_i+\zeta_i,\qquad &\text{where~}\zeta_i\sim\mathcal{N}(0,\sigma^2),\\
    \text{and~} m_i=\mu_j \quad\text{if}\quad &\xi_{j-1}<i\le\xi_j,\quad i\in[n],~j\in[K+1].
\end{aligned}
\end{equation}
As before, we take $\xi_0=0$ and $\xi_{K+1}=n$, and, to make the model identifiable, we assume $\mu_j\neq \mu_{j+1}$ for each $j\in [K]$. Let $\mu=(\mu_1,\ldots,\mu_{K+1})$ collect all the segment means. We can then represent the mean-shift model as a parametric family, indexed by $\theta=(\bxi,\mu,\sigma^2)$.

In the following sections, we use the Gaussian model~\eqref{model:gaussian_mean_shift} to illustrate e-closure certification for change-region localization and segmentation, and then develop a distribution-free construction for change profiles.

\section{Change-region localization}\label{sec:change_regions}
Consider the Gaussian mean-shift model~\eqref{model:gaussian_mean_shift}, where $\sigma^2$ is known to the practitioner and the analyst, while the segment means, the number of changepoints, and their locations are all unknown. We develop certified changepoint reports for the change-region localization task described in~\Cref{task:change_regions}. As noted earlier, we can embed this task in our general framework from Section~\ref{sec:general_framework}, with $\Acal$ as defined in~\eqref{eq:spaces_change_region} and $\Rcal\subseteq 2^\Acal$. Two specific examples of reporting rules are as follows:
\begin{enumerate}
    \item \textbf{Disjoint windows:} One can take
    \[
    \Rcal=\left\{\{a_1,\ldots,a_k\}: k\ge 1,~
    a_i\in\Acal,~a_i\cap a_j=\emptyset~\text{for }i\neq j\right\}
    \cup\bigl\{\emptyset\bigr\},
    \]
    meaning that the analyst may report disjoint windows or abstain. Each reported window can be interpreted as isolating one or more changes from the rest. Such a report allows the practitioner to focus on a small fraction of the timeline when investigating the changes further.

    \item \textbf{Partition:} One can alternatively take
    \[
    \Rcal=\left\{\{a_1,\ldots,a_k\}: k\ge 1,~
    a_i\in\Acal,~a_i\cap a_j=\emptyset~\text{for }i\neq j,~
    \bigcup_{i=1}^{k}a_i=[n-1]\right\}
    \cup\bigl\{\emptyset\bigr\}.
    \]
    This reporting rule gives a partition of the whole timeline into disjoint windows, each asserting the presence of at least one change. The motivation is to break down the original localization problem into smaller problems, each potentially involving only one or a few changes. One can then conduct a more exhaustive search within each window or, when a single change is anticipated, apply existing localization methods such as \conch{}~\citep{hore2026conformal}.
\end{enumerate}
In this Gaussian mean-shift model, let $\theta=(\bxi,\mu)$ denote the true parameter, and for each $\bt\in\Tcal$, write $\Pcal_{\bt}=\{P_\theta:\theta\in\Theta_\bt\}$ for the corresponding family of Gaussian models compatible with the changepoint configuration $\bt$.

The analyst can aim to control either the expected proportion of false discoveries or the probability of making any false discovery. These two requirements can be formalized by FDR and FWER control: given $\alpha\in(0,1)$, the reported collection of regions $\{\hat{W}_1,\ldots,\hat{W}_{\hat{K}}\}$ must satisfy
\begin{equation}\label{eq:false_windows_risk}
\begin{aligned}
\sup_{\bxi\in\Tcal}\sup_{P\in\Pcal_{\bxi}}
\E_{\bX\sim P}\left[
\frac{\bigl|\{\ell\in[\hat{K}]:
\hat{W}_\ell\cap\{\xi_1,\ldots,\xi_K\}=\emptyset\}\bigr|}
{\hat{K}\vee1}
\right]
&\le\alpha,\quad\text{or} \\
\sup_{\bxi\in\Tcal}\sup_{P\in\Pcal_{\bxi}}
\P_{\bX\sim P}\left(
\text{there exists }\ell\in[\hat{K}]:
\hat{W}_\ell\cap\{\xi_1,\ldots,\xi_K\}=\emptyset
\right)
&\le\alpha,
\end{aligned}
\end{equation}
respectively.
As mentioned in~\Cref{task:change_regions}, we can associate the report of a window $[s,t]$ with the assertion~\eqref{eq:assertion_change_region}.
Consequently, within our general framework, if we use the losses $\ell_{\rm FWE}$ and $\ell_{\rm FDP}$ from Section~\ref{sec:general_framework}, the risk control in~\eqref{eq:goal} reduces to the desired FWER and FDR guarantees, respectively.

\subsection{E-closure certification}

We use the unified e-closure recipe from Section~\ref{subsec:eclosure_certificates} to construct valid changepoint reports. It therefore suffices to construct intersection e-values. Under the Gaussian mean-shift model, for each $A\subseteq\Acal$, the intersection null hypothesis simplifies to
\[
H_A:m_s=\cdots=m_{t+1}
\quad\text{for every }[s,t]\in A,
\]
which states that none of the windows in $A$ contains a mean shift. First, we construct an e-value for each window and then aggregate these e-values over all the windows in a collection $A$. For a given window $W=[s,t]$, let $M_W:=\lfloor(s+t
+1)/2\rfloor$ be its midpoint and define
\begin{equation}\label{eq:gaussian_window_evalue}
Y_W:=
\frac{\frac{1}{t-M_W+1}\sum_{j=M_W+1}^{t+1}X_j
-\frac{1}{M_W-s+1}\sum_{j=s}^{M_W}X_j
}{\sigma\sqrt{(t-M_W+1)^{-1}+(M_W-s+1)^{-1}}},
\qquad
e_W(\bX):=\frac{\exp(Y_W^2/4)}{\sqrt2}.
\end{equation}
Under the null $H_W:m_s=\cdots=m_{t+1}$, the observations $X_s,\ldots,X_{t+1}$ are independent Gaussian random variables with a common mean and variance $\sigma^2$. Therefore, one can verify that $Y_W\sim\mathcal N(0,1)$ and hence $\E[e_W(\bX)]=1$ under $H_W$. These local e-values can then be used to construct intersection e-values. For each nonempty $A\subseteq\Acal$, define
\begin{equation}\label{eq:gaussian_window_intersection}
E_A(\bX):=\frac1{|A|}\sum_{W\in A}e_W(\bX),
\end{equation}
and set $E_\emptyset:=0$. The statistic $E_A$ averages the local evidence against the hypotheses $H_W$ across windows $W\in A$, and is a valid e-value for $H_A$, as recorded below.

\begin{lemma}\label{lem:gaussian_window_evalues}
Under the model~\eqref{model:gaussian_mean_shift} with known variance $\sigma^2$, $E_A(\bX)$ defined in~\eqref{eq:gaussian_window_intersection} is a valid e-value for $H_A$, for every $A\subseteq\Acal$.
\end{lemma}

\begin{proof}
The claim is immediate for $A=\emptyset$. Otherwise, fix a changepoint configuration $\bxi$ and a distribution $P\in\Pcal_{\bxi}$, and suppose $H_A$ holds. Each $W\in A$ then satisfies $H_W$, so
\[
\E_P[E_A(\bX)]
=\frac1{|A|}\sum_{W\in A}\E_P[e_W(\bX)]
=1.
\]
This proves the result.
\end{proof}

The validity of $E_A$ does not require the local e-values to be independent or the windows to be disjoint. Finally, we can apply the e-closure certificate from~\eqref{eq:closure} with these e-values. By Theorem~\ref{thm:closure}, measurable reports selected from $\Rcal_\alpha(\ell_{\rm FDP},E)$ and $\Rcal_\alpha(\ell_{\rm FWE},E)$ attain the desired FDR and FWER control, respectively. The analyst may optimize a secondary objective over the certified reports, such as maximizing the number of reported windows. The empty report is always certified and can be returned when no nonempty report is certified.

Here, we have exploited the structure of the Gaussian mean-shift model to construct intersection e-values. Appendix~\ref{app:df_change_regions} gives a distribution-free construction for the same reporting task.

\subsection{Computing the certificate}\label{sec:gaussian_window_computation}

Once we have the e-values for each window as defined in~\eqref{eq:gaussian_window_evalue}, the e-closure certificate in~\eqref{eq:closure} requires checking an inequality for every $A\subseteq\Acal$, and the number of such collections is exponential in $|\Acal|$. However, we can exploit the structure of the intersection e-values in~\eqref{eq:gaussian_window_intersection} to simplify the certificate for both FDP and FWE losses without enumerating these collections. We elaborate on this below.

First, we study the e-closure certificate for FDR control. For a given nonempty report $R\in\Rcal$, the e-closure certificate~\eqref{eq:closure} with the FDP loss requires that
\[
\frac{|R\cap A|}{|R|}
\le
\frac{\alpha}{|A|}\sum_{W\in A}e_W(\bX)
\qquad\text{for every nonempty }A\subseteq\Acal.
\]
Rearranging the above inequality gives the following equivalent criterion:
\[
\sum_{W\in A}
\left(e_W(\bX)-\frac{|R\cap A|}{\alpha|R|}\right)
\ge 0
\qquad\text{for every }A\subseteq\Acal.
\]
This holds trivially if $R\cap A=\emptyset$. If instead $|R\cap A|=k$ for some $k\in[|R|]$, then it suffices to verify the criterion for the collection $A$ with $|R\cap A|=k$ for which the left-hand side is the smallest. Such a collection can be formed by including the $k$ windows in $R$ with the smallest e-values and all the windows outside $R$ such that $e_W(\bX)<k/(\alpha|R|)$.

Formally, we start by ordering the local e-values of the reported windows as $e_{(1)}\le\cdots\le e_{(|R|)}$. Then, the e-closure certificate for the FDP loss simplifies to
\begin{equation}\label{eq:gaussian_window_fdr}
\sum_{i=1}^{k}e_{(i)}
\ge
\frac{k^2}{\alpha|R|}
+\sum_{W\in\Acal\setminus R}
\left(\frac{k}{\alpha|R|}-e_W(\bX)\right)_+
\qquad\text{for every }k\in[|R|],
\end{equation}
where we write $(x)_+:=\max\{x,0\}$. In particular, we only need to check $|R|$ inequalities to certify a given report $R$.

A similar approach can be used for FWER control. For the FWE loss, since the inequality holds trivially whenever $R\cap A=\emptyset$, to verify the e-closure certificate, it suffices to check that
\[
\sum_{V\in A}
\left(e_V(\bX)-\frac{1}{\alpha}\right)
\ge0
\qquad\text{for every }A\subseteq\Acal
\text{ with }R\cap A\ne\emptyset.
\]
In particular, by choosing $A=\{W\}$ for each $W\in R$, we must have $e_W(\bX)\ge1/\alpha$ for every reported window. In fact, for a given window $W\in R$, among all collections $A$ containing $W$, the left-hand side in the above display is minimized by including $W$ along with every window $V\in\Acal$ for which $e_V(\bX)<1/\alpha$. Thus, the e-closure certificate for the FWE loss simplifies to
\begin{equation}\label{eq:gaussian_window_fwer}
e_W(\bX)
\ge
\frac{1}{\alpha}
+\sum_{V\in\Acal}
\left(\frac{1}{\alpha}-e_V(\bX)\right)_+
\qquad\text{for every }W\in R.
\end{equation}
For FWER control, any allowable collection of windows satisfying~\eqref{eq:gaussian_window_fwer} is certified. 
\subsection{Numerical experiments}

\begin{figure}[t]
    \centering
    \includegraphics[width=\textwidth]{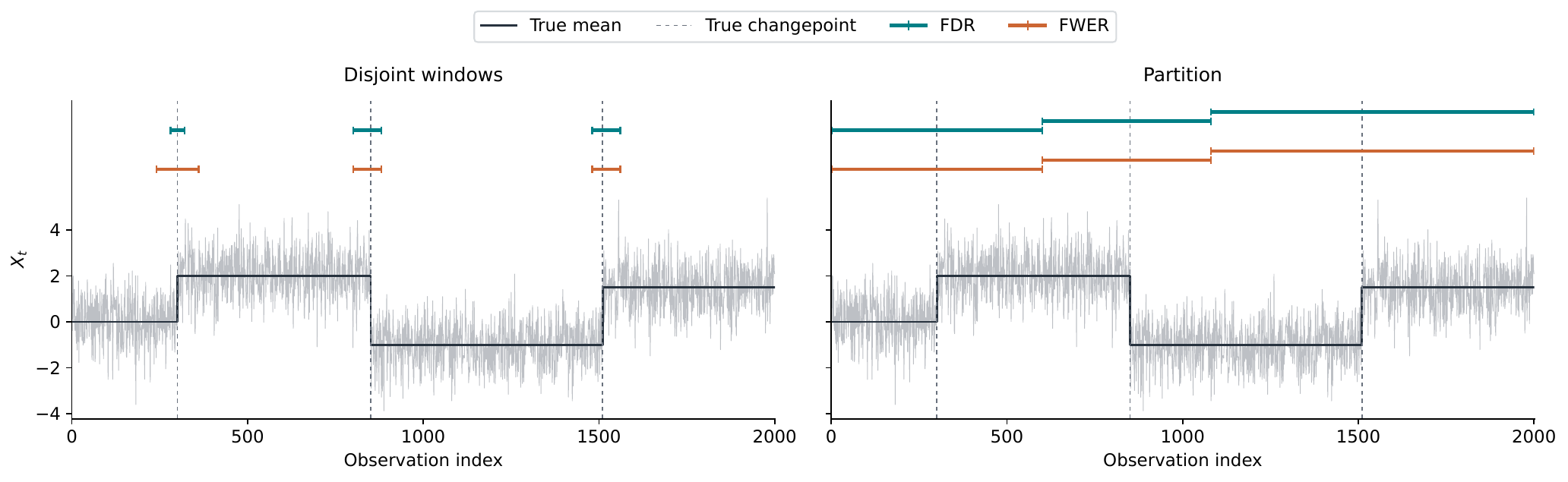}
    \caption{Disjoint window reports (left) and partition reports (right) certifying change in regions. The observed sequence is plotted in gray, the solid dark line shows the true mean, and the dashed vertical lines mark the true changepoints. Intervals depicted in blue and orange illustrate the reports under FDR and FWER control, respectively, at level $\alpha=0.05$.}
    \label{fig:gaussian_regions_example}
\end{figure}

We now demonstrate the task of certifying change in regions under the Gaussian mean-shift model~\eqref{model:gaussian_mean_shift} with $n=2000$ and $\sigma^2=1$. For $\delta>0$, the sequence has three changepoints at time points $300$, $850$, and $1510$, and the means of the four successive segments are given by $0$, $\delta$, $-\delta/2$, and $3\delta/4$, respectively. The parameter $\delta\ge0$ controls the strength of the changes; in particular, when $\delta=0$, there are no changes. Our action space is given by
\[
\Acal=\Bigl\{[40i+1,40j-1]: i,j\in \mathbb{Z},~0\le i<j\le 50\Bigr\}.
\]
Recall that a window $[s,t]$ is associated with an observation block $[s,t+1]$. Thus, the observation blocks associated with this action space consist of one or more consecutive blocks of $40$ observations.

We evaluate two reporting rules: disjoint windows and partitions. For each reporting rule, we consider both FDR and FWER control at level $\alpha=0.05$ and select a certified report containing the largest possible number of windows. For disjoint-window reports, ties are resolved by first minimizing total window length and then maximizing the sum of the log e-values of the windows in the report. For a nonempty partition, total window length is always $n$, so ties are resolved directly by maximizing the sum of the log e-values of the windows in the report. If no nonempty report is certified, we abstain.

Figure~\ref{fig:gaussian_regions_example} shows all the reports for one simulated sequence at $\delta=2$. All four reports contain three windows, each covering a true change. For disjoint-window reporting, FDR control gives a narrower window around the first change than FWER control. For partition reports, both criteria return the same three regions.

\begin{figure}[t]
    \centering
    \includegraphics[width=\textwidth]{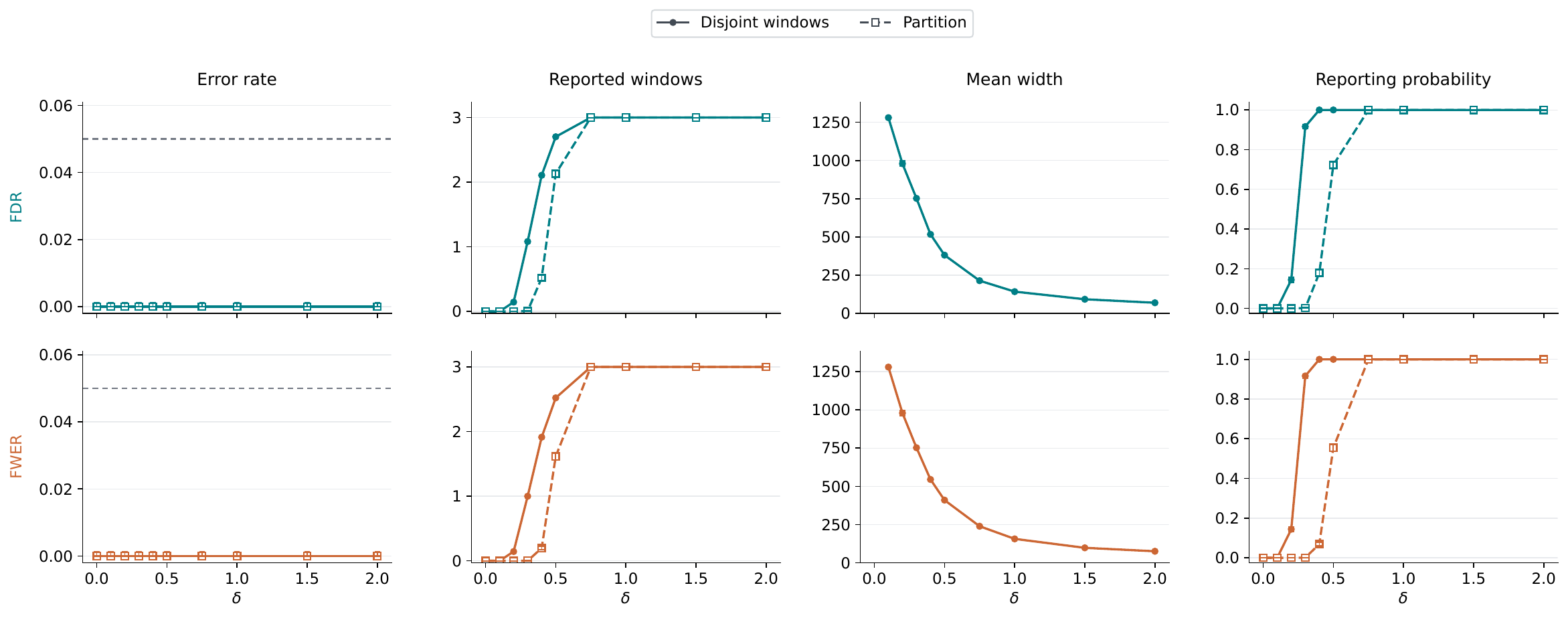}
    \caption{Efficiency of changepoint reports against signal strength $\delta$. The top and bottom rows use FDR and FWER control, respectively, at level $\alpha=0.05$. From left to right, the columns show the estimated error rate, the average number of reported windows, the average window width conditional on reporting, and the proportion of nonempty reports. As $\delta$ increases, the proportion of nonempty reports increases to $1$, and the disjoint windows isolate the changes within progressively smaller regions.}
    \label{fig:gaussian_regions_delta_sweep}
\end{figure}

Next, we vary $\delta$ over $\{0,0.1,0.2,0.3,0.4,0.5,0.75,1,1.5,2\}$ and use $3000$ independent repetitions at each value. Figure~\ref{fig:gaussian_regions_delta_sweep} summarizes our findings. From left to right, we plot the estimated error rate, the average number of reported windows, the mean width of reported windows conditional on reporting, and the empirical probability of a nonempty report. We plot mean width only for disjoint reports, since, for partition reports, the mean length remains the same for a fixed number of reported windows. Across all values of $\delta$, the estimated FDR and FWER remain below $\alpha=0.05$, consistent with our theory. When $\delta$ is small, changes are difficult to identify, so the proportion of nonempty reports and the average number of reported windows are both low. As $\delta$ increases, the reporting rate gradually reaches $1$, and the average number of windows approaches the true number of changes, $3$. For disjoint-window reporting, as $\delta$ increases, the mean width of the reported intervals also decreases, as we are able to isolate the true changes more accurately. An interesting observation is that, for weaker signals, local disjoint reports are often available even when a partition cannot be certified. For instance, at $\delta=0.5$, a disjoint report is returned in every repetition, while a partition is returned in $72.3\%$ of repetitions under FDR control and $55.5\%$ under FWER control.

\section{Segmentation with quality certification}
\label{sec:segmentation_quality}
In this section, we work under the Gaussian mean-shift model~\eqref{model:gaussian_mean_shift} and develop certified changepoint reports for the segmentation task described in~\Cref{task:segmentation}. As explained there, we can view it as an instance of our general framework from Section~\ref{sec:general_framework} with $\Acal=\Tcal$, where $\Tcal$ is defined in~\eqref{eq:spaces_segmentation}, and $\Rcal=\{\emptyset\}\cup \{\{\bt\}:\bt\in \Acal\}$. Let $\theta=(\bxi,\mu,\sigma^2)$ denote the true parameter, and for each $\bt\in\Tcal$, write $\Pcal_{\bt}=\{P_\theta:\theta\in \Theta_\bt\}$ for the corresponding family of Gaussian models that are compatible with that changepoint configuration $\bt$. 

The analyst's goal is to report a segmentation that approximates the true data-generating distribution in terms of the KL divergence at a practitioner-specified resolution. That is, given $\varepsilon>0$ and $\alpha\in (0,1)$, the report $\widehat R$ must satisfy
\begin{equation}\label{eq:likelihood_explanation_risk}
\sup_{\bxi\in\Tcal}\sup_{P_\theta\in\Pcal_{\bxi}}
\P_{\bX\sim P_\theta}
\left(\exists\,\bt\in\widehat R:
D(\bt;\theta)>\varepsilon\right)
\le\alpha.
\end{equation}
where we write $D(\bt;\theta)
:=\frac1n\inf_{P'\in\Pcal_{\bt}}\mathrm{KL}(P_\theta\,\|\,P')$ for brevity. In words, with probability at least $1-\alpha$, the analyst either abstains or reports a segmentation that explains the true distribution at resolution $\varepsilon$. Note that the report $\{\emptyset\}$ represents the no-change segmentation and, unlike abstention, must satisfy the quality certificate. The choice of Kullback--Leibler divergence in evaluating segmentation is motivated by the use of likelihood maximization in many existing segmentation methods: maximizing expected log likelihood under the true distribution is equivalent to minimizing KL divergence from that distribution.

As mentioned in \Cref{task:segmentation}, we can therefore associate the report of a candidate segmentation $\bt\in\Acal$ with the assertion \[
\bt\simeq_P\bxi
\quad\Longleftrightarrow\quad
D(\bt;\theta)\le\varepsilon.
\] 
Consequently, within our general framework, if we use the family-wise error loss $\ell_{\rm FWE}$ defined in Section~\ref{sec:general_framework}, the risk control in~\eqref{eq:goal} reduces to the desired guarantee in~\eqref{eq:likelihood_explanation_risk}.

\subsection{E-closure certification}

We will use the general e-closure certification from Section~\ref{subsec:eclosure_certificates} along with the intersection e-value construction given in Section~\ref{subsec:likelihood_evalues}. In particular, for each $A\subseteq\Acal$, we can write
\[
N^\star(A)
=
\left\{\theta\in\Theta:
D(\bt;\theta)>\varepsilon
\quad\text{for every }\bt\in A
\right\}
\]
to collect all parameter values $\theta$ for which every candidate segmentation $\bt\in A$ is deemed inadequate to explain $P_\theta$. With this simplification of $N^\star(A)$, we can construct the cross-fitted intersection e-values $E_A$ as in~\eqref{eq:parametric_e_values}. Note that in this construction, although the likelihoods are evaluated on the odd- and even-indexed observations separately, $D$ and $N^\star(A)$ are defined over the full timeline.

Since reports contain at most one action and $E_A\ge E_{\{\bt\}}$ whenever $\bt\in A$, the collection of certified reports simplifies to
\[
\widehat{\Rcal}_\alpha
=
\{\emptyset\}
\cup
\left\{
\{\bt\}:\bt\in\Tcal,\quad
E_{\{\bt\}}(\bX)\ge1/\alpha
\right\}.
\]
Any measurable report selected from $\widehat{\Rcal}_\alpha$ satisfies the quality guarantee in~\eqref{eq:likelihood_explanation_risk}. The analyst may therefore optimize a secondary objective over the certified reports. A natural approach is as follows: one can first obtain an initial estimate of the segmentation $\tilde{\bt}$ using all the observations and some off-the-shelf segmentation procedure. This initial estimate may or may not satisfy the quality certificate, so we calibrate it by searching greedily around $\tilde{\bt}$ and returning the closest certified candidate. If no candidate can be certified, we abstain. Since the e-closure guarantee holds for any data-dependent selection among the certified reports, the validity of the final report continues to hold.

To compute the e-values as in~as in~\eqref{eq:parametric_e_values}, one need to find the supremum of likelihood restricted to $N^\star(A)$, which may be difficult. However, in practice, one can instead use an upper bound on the restricted supremum of likelihoods, which preserves the statistical guarantee but may be conservative. 

For the Gaussian mean-shift model, however, we can obtain an efficient upper bound on the restricted likelihood. Writing $\mathbf m=(m_1,\ldots,m_n)$ for the true mean vector and $\Pi_{\bt}$ for the orthogonal projection onto the space of piecewise constant vectors corresponding to the changepoint configuration $\bt$, we have
\[
D(\bt;\theta)=\frac12\log\left(
1+\frac{\|\mathbf m-\Pi_{\bt}\mathbf m\|^2}{n\sigma^2}
\right).
\]
Consequently, under $H_{\{\bt\}}$, we have $\|\mathbf m-\Pi_{\bt}\bX\|^2\ge \|\mathbf m-\Pi_{\bt}\mathbf m\|^2>n\sigma^2(e^{2\varepsilon}-1)$. We exploit this inequality to bound the restricted likelihood via a Lagrangian relaxation.

Suppose we train on the odd-indexed observations and evaluate the likelihood on the even-indexed observations. Let $n_{\rm even}=\lfloor n/2\rfloor$ and $\mathcal M$ denote the collection of mean vectors admissible under the parameter space $\Theta$. For any $\lambda\ge0$, define
\[
b_\lambda(\bt):=
\inf_{\mathbf m\in\mathcal M}
\left\{
\sum_{j=1}^{n_{\rm even}}(X_{2j}-m_{2j})^2
-\lambda\|\mathbf m-\Pi_{\bt}\bX\|^2
\right\}.
\]
Hence, for every parameter
$\theta\in N^\star(\{\bt\})$, we have
\[
\sum_{j=1}^{n_{\rm even}}(X_{2j}-m_{2j})^2
\ge b_\lambda(\bt)+\lambda\|\mathbf m-\Pi_{\bt}\bX\|^2
\ge b_\lambda(\bt)+\lambda n\sigma^2(e^{2\varepsilon}-1).
\]
Substituting this lower bound into the Gaussian log-likelihood and maximizing over $\sigma^2>0$, whenever $b_\lambda(\bt)>0$, we obtain
\[
\sup_{\theta\in N^\star(\{\bt\})}
\log f_\theta(\bX_{\rm even})
\le
-\frac{n_{\rm even}}{2}
\left(1+\log\frac{2\pi b_\lambda(\bt)}{n_{\rm even}}\right)
-\frac{\lambda n}{2}(e^{2\varepsilon}-1).
\]
We take the smallest such upper bound over a grid of nonnegative values of $\lambda$. An analogous construction applies when swapping the role of odd and even splits. Substituting these likelihood bounds into~\eqref{eq:parametric_e_values} yield efficient e-values for practical use.

\subsection{Numerical simulations}
\label{sec:segmentation_numerical}

We now demonstrate how our proposed quality certificates for segmentations can be used.

\subsubsection{Illustration of quality certificates for candidate segmentations}
\begin{figure}[t]
    \centering
    \includegraphics[width=\linewidth]{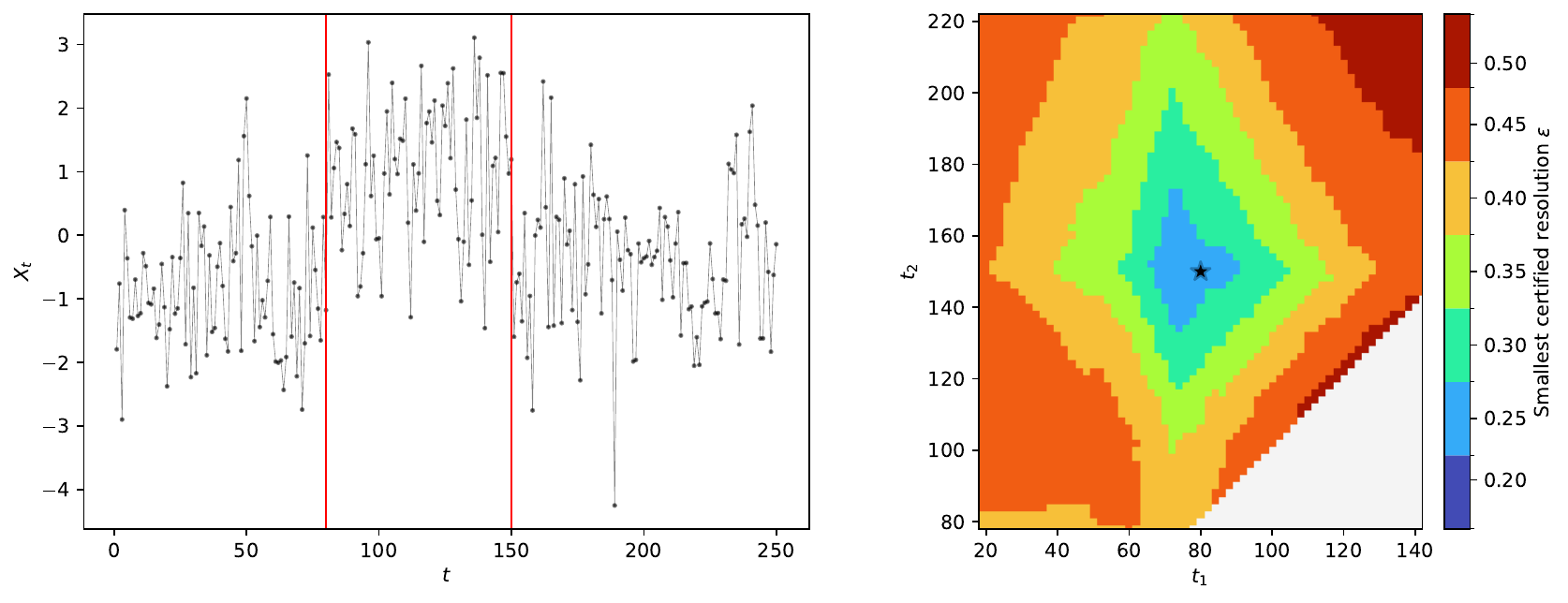}
    \caption{Left: simulated observations, with the true changepoints marked by red vertical lines. Right: each candidate segmentation $(t_1,t_2)$ is colored by the smallest tolerance $\varepsilon$ at which it is certified. The black star marks the true changepoint configuration $\bxi$. Increasing the tolerance $\varepsilon$ enlarges the collection of certified segmentations.}
    \label{fig:segmentation_quality_example}
\end{figure}

We first consider a simplified setting where $K=2$ is known to the analyst and illustrate the quality certificates for candidate segmentations. We simulate an ordered sequence of $n=250$ observations from the Gaussian mean-shift model~\eqref{model:gaussian_mean_shift}, with changepoints $\bxi=(80,150)$, segment means $\mu=(-1,1,-0.5)$, and $\sigma^2=1$. The left panel of Figure~\ref{fig:segmentation_quality_example} displays the simulated observations. We take $\alpha=0.1$ and vary $\varepsilon\in\{0.2,0.25,\ldots,0.5\}$. At each $\varepsilon$, we evaluate the e-closure certificates for all candidate segmentations $(t_1,t_2)$ with $t_1<t_2$, restricting the candidate changepoint locations to $\{2,4,6,\ldots,248\}$. The right panel of Figure~\ref{fig:segmentation_quality_example} gives a heatmap showing the minimum tolerance $\varepsilon$ at which each candidate segmentation can be certified. At $\varepsilon=0.2$, no segmentation is certified. As the tolerance increases, more segmentations become admissible: at $\varepsilon=0.3$, $477$ candidate segmentations are certified, while at $\varepsilon=0.5$, all $7{,}626$ candidate segmentations are certified.

\subsubsection{Calibration of a given segmentation algorithm via quality certification}
Next, we consider a more general setting in which the number of changepoints $K$ is unknown, but the practitioner specifies there can be at most ten changepoints, with each true segment containing at least $40$ observations.
We simulate $n=1000$ observations from the Gaussian mean-shift model with $\sigma^2=1$ and six changepoints at $\bxi=(100,300,400,500,700,900)$. We take the first segment mean to be $\mu_1=1$ and generate the remaining means recursively as
\[
\mu_{k+1}=\mu_k+\delta S_k A_k,\qquad k\in[6],
\]
where $S_1,\ldots,S_6\stackrel{\mathrm{i.i.d.}}{\sim}\mathrm{Rad}$ and $A_1,\ldots,A_6\stackrel{\mathrm{i.i.d.}}{\sim}\mathrm{Unif}(0.8,1.2)$, independently. The parameter $\delta\ge0$ controls the strength of the changes; when $\delta=0$, there are no distributional changes.

We first obtain a segmentation $\tilde{\bt}$ using the kernel-based changepoint detection (KCP) procedure. Starting from $\tilde{\bt}$, we search nearby segmentations by deleting at most two proposed changepoints or shifting individual changepoints by at most $20$ positions. We consider these candidates in order of proximity to $\tilde{\bt}$ and report the first one satisfying the e-closure certificate, or abstain if none can be certified. To assess the quality of the initial KCP segmentation, we further define
\[
\varepsilon_{\mathrm{KCP}}
:=
\inf\left\{u\ge0:
E_{\{\tilde{\bt}\}}^{(u)}(\bX)\ge1/\alpha
\right\},
\]
where $E_{\{\tilde{\bt}\}}^{(u)}$ denotes its e-value at tolerance $u$. Thus, $\varepsilon_{\mathrm{KCP}}$ is the smallest resolution at which the initial KCP segmentation can be certified.

\begin{figure}[t]
    \centering
    \includegraphics[width=\linewidth]{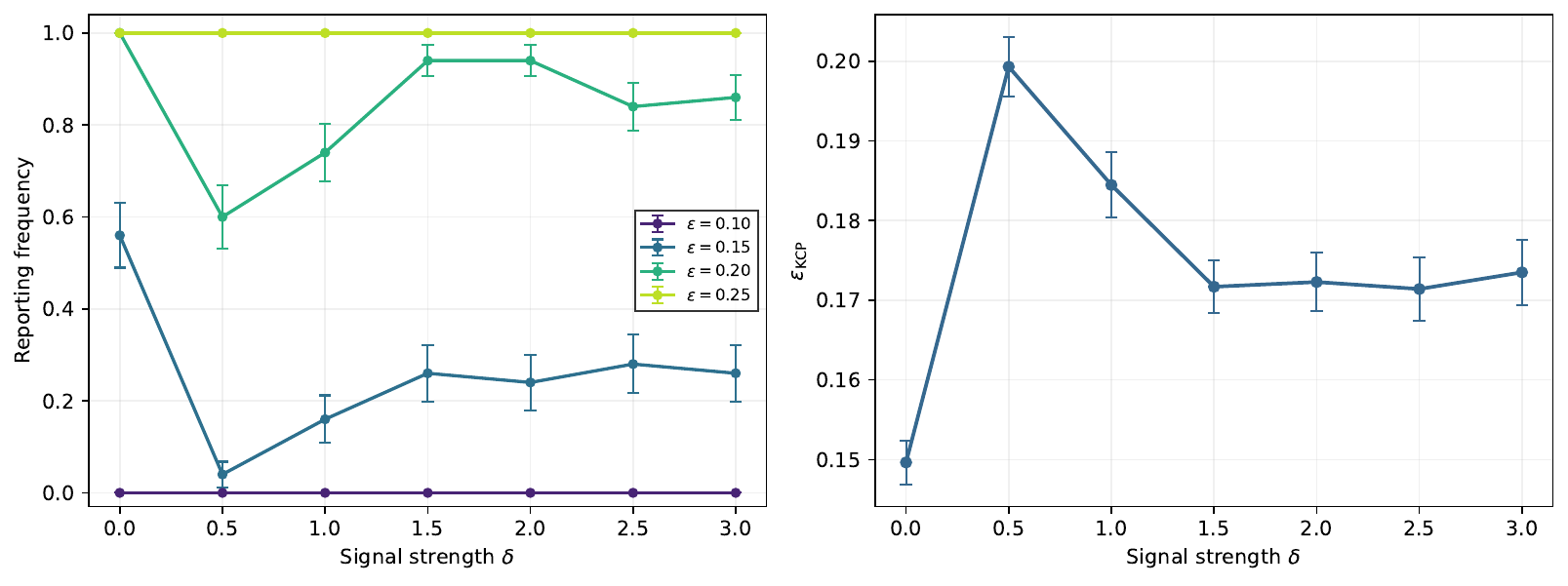}
    \caption{Left: frequency of nonempty reports against the signal strength $\delta$, for different tolerances $\varepsilon$. Nonempty reports include the certified no-change segmentation. Right: average minimum tolerance $\varepsilon_{\mathrm{KCP}}$ required to certify the initial KCP segmentation. Error bars represent one standard error over $50$ independent repetitions. Stronger changes generally lead to more frequent reporting and smaller certification tolerances.}
    \label{fig:segmentation_quality_simulation}
\end{figure}

We take $\alpha=0.1$ and vary $\varepsilon\in\{0.1,0.15,0.2,0.25\}$. In the left panel of Figure~\ref{fig:segmentation_quality_simulation}, we plot the proportion of nonempty reports against the signal strength $\delta$. There are several interesting observations. First, at the strictest tolerance $\varepsilon=0.1$, our method does not certify any segmentation in these simulations, highlighting the difficulty of quality certification in finite samples. As $\varepsilon$ increases, we observe a high reporting frequency at $\delta=0$, which drops sharply for small positive $\delta$. This is because, when $\delta=0$, any segmentation can approximate the true distribution arbitrarily well by taking nearly identical segment means. However, for weak but nonzero changes, such as $\delta=0.5$, finding and certifying a sufficiently accurate segmentation becomes harder. As $\delta$ increases further, identifying the changes becomes easier, and the reporting frequency increases steadily.

In the right panel of Figure~\ref{fig:segmentation_quality_simulation}, we plot $\varepsilon_{\mathrm{KCP}}$ against $\delta$. Consistent with the previous observation, the initial KCP segmentation is easier to certify at $\delta=0$ than at $\delta=0.5$. As the signal strength increases further, the KCP segmentation can be certified at progressively smaller tolerances.

\section{Change profiles with alignment certificates}\label{sec:change_profiles}

In this section, we work in a distribution-free setting and develop certified changepoint reports for the change-profile task described in~\Cref{task:change_profile}. We make no assumptions on the distribution of $\bX$ beyond the following:
\begin{assumption}\label{ass:exchangeability}
For each $k\in[K+1]$, the segment $(X_{\xi_{k-1}+1},\ldots,X_{\xi_k})$ is exchangeable; that is, for any permutation $\pi:\{\xi_{k-1}+1,\ldots,\xi_k\}\mapsto\{\xi_{k-1}+1,\ldots,\xi_k\}$,
\[
(X_{\xi_{k-1}+1},\ldots,X_{\xi_k})\overset{d}{=}(X_{\pi(\xi_{k-1}+1)},\ldots,X_{\pi(\xi_k)}).
\]
Also, if $K \geq 1$, the segments $(X_{\xi_{k-1}+1},\ldots,X_{\xi_k})$ are mutually independent across $k\in[K+1]$. 
\end{assumption}
Note that when $K=0$, this assumption simply states that the whole data sequence $\bX$ is exchangeable. In particular, we require independence across segments, but the observations within the same segment may be dependent. For a simpler interpretation, however, one may consider the \emph{piecewise i.i.d.\ model}, where observations within the $k$-th segment are i.i.d.\ from some distribution $P_k$, with $P_k\neq P_{k+1}$ for $k\in [K]$.
In this piecewise i.i.d.\ model, we assume no further knowledge of $\Xcal$ or of the distributions $P_1,\ldots,P_{K+1}$.

The analyst needs to report a change profile from $\Acal$, defined in~\eqref{eq:spaces_change_profile}, and the reporting rule is $\Rcal=\{\{a\}:a\in\Acal\}$. In particular, the analyst must always take an action, and reporting the uniform profile $\bw_0=(\frac{1}{n-1},\ldots,\frac{1}{n-1})$ is interpreted here as abstention, in which no strong claim of a change is made in any local region. Change profiles are particularly useful when $K\ll n$, so that it is possible to report a meaningful change profile that is substantially different from $\bw_0$. Ideally, we want the change profile to provide a smooth approximation of the underlying change configuration. We therefore define the misalignment score of a change profile $\bw$ with a changepoint configuration $\bxi$ by
\[
\mathcal{M}(\bw;\bxi,h):=\!\!\!
\sum_{\substack{j\in[n-1]:\\ \min_{k\in [K]} |j-\xi_k|> h}}\!\!\! w_j,
\]
and search for a change profile with a low misalignment score. Formally, given $h\in[n-1]$ and $\varepsilon\in(0,1)$, we require the following alignment guarantee for the reported change profile:
\begin{equation}\label{eq:profile_quality_risk}
\sup_{\bxi\in\Tcal}\sup_{P\in\Pcal_{\bxi}}
\P_{\bX\sim P}\left(\widehat{\bw}\ne\bw_0,\,
\mathcal{M}(\widehat{\bw};\bxi,h)>\varepsilon\right)\le\alpha.
\end{equation}
That is, with probability at least $1-\alpha$, either the analyst abstains or returns an $\varepsilon$-aligned nonuniform change profile. Moreover, we want this guarantee to hold for any changepoint configuration $\bxi$ and any admissible distribution $P\in\Pcal_{\bxi}$ (that is, any distribution satisfying the conditions in \Cref{ass:exchangeability}).

In fact, this guarantee can be attained within our general framework. We can first associate each action $\bw\in\Acal$ with the assertion
\[
\bw\simeq_P\bxi
\quad\Longleftrightarrow\quad
\bw=\bw_0
\quad\text{or}\quad
\mathcal{M}(\bw;\bxi,h)\le\varepsilon,
\]
and then if we use the family-wise error loss $\ell_{\rm FWE}(R,N)=\One{R\cap N\ne\emptyset}$, the risk control in \eqref{eq:goal} with threshold $\tau=\alpha$ reduces to the alignment guarantee for change profiles given in~\eqref{eq:profile_quality_risk}.

\subsection{E-closure certification}
We follow the unified e-closure certification recipe from Section~\ref{subsec:eclosure_certificates}, for which it suffices to construct intersection e-values. In particular, we start by noting that for any $A\subseteq\Acal$, the intersection hypothesis simplifies to
\[
H_A:
\bw\ne\bw_0\ \text{and}\ \mathcal{M}(\bw;\bxi,h)>\varepsilon
\quad\text{for every }\bw\in A,
\]
which posits that every change profile in $A$ is nonuniform and misaligned at tolerance $\varepsilon$. To apply the construction in Section~\ref{subsec:eclosure_certificates}, we need to define an e-value for each $H_A$. To that end, for each $i\in[n-1]$, we define the local null hypothesis
\[
H_i:~\min_{k\in[K]} |i-\xi_k|>h,
\]
i.e., the $h$-neighborhood of index $i$ contains no distributional changes. We first construct an e-value for $H_i$. Let $l_i=\max\{1,i-h\}$ and $r_i=\min\{n,i+h+1\}$ be the endpoints of the corresponding observation window. Suppose that, for each $i\in[n-1]$, we have a score function $T_i:\Xcal^{r_i-l_i+1}\to[0,\infty)$ that quantifies the evidence for a distributional change within $(X_{l_i},\ldots,X_{r_i})$, with larger values indicating stronger evidence against exchangeability. For instance, given real-valued observations, we may take
\[
T_i(X_{l_i},\ldots,X_{r_i}):=
\left|\frac{\sum_{j=l_i}^i X_j}{i-l_i+1}
-\frac{\sum_{j=i+1}^{r_i} X_j}{r_i-i}\right|.
\]
If there are no changes among these observations, we expect the two empirical means to be similar, resulting in a small value of $T_i$ and thus weak evidence against exchangeability.

Once we have such a score for each $i\in[n-1]$, we draw $B\ge1$ independent uniform permutations $\pi_{i,1},\ldots,\pi_{i,B}$ of $\{l_i,\ldots,r_i\}$, independently of the observed data $\bX$, and write
\[
T_{i,0}:=T_i(X_{l_i},\ldots,X_{r_i}),\qquad
T_{i,b}:=
T_i(X_{\pi_{i,b}(l_i)},\ldots,X_{\pi_{i,b}(r_i)}),
\quad b\in[B].
\]
We then define the local e-value as
\begin{equation}\label{eq:local_evalue_change_profile}
    e_i(\bX):=
\frac{T_{i,0}}{\frac{1}{B+1}\sum_{b=0}^B T_{i,b}}.
\end{equation}
We set $e_i=0$ when the denominator is zero. Under $H_i$, the observations $(X_{l_i},\ldots,X_{r_i})$ are exchangeable. Consequently, by construction, the scores $T_{i,0},\ldots,T_{i,B}$ are exchangeable, and $\E[e_i(\bX)]\le 1$, with equality if the denominator is positive almost surely.

These local e-values then lead to intersection e-values as follows. For each $A\subseteq\Acal$ with $\bw_0\notin A$, define
\begin{equation}\label{eq:profile_intersection_evalue}
\begin{aligned}
\mathcal U_{A,\varepsilon}
&:=\left\{\bu\in[0,1]^{n-1}:\sum_{i=1}^{n-1}w_i u_i\ge\varepsilon
\ \text{for every }\bw\in A\right\},\\
E_A(\bX)
&:=\min_{\bu\in\mathcal U_{A,\varepsilon}}
\left\{\frac{\sum_{i=1}^{n-1}e_i(\bX)u_i}{\sum_{i=1}^{n-1}u_i}\right\}.
\end{aligned}
\end{equation}
For nonempty $A$, the set $\mathcal U_{A,\varepsilon}$ is compact and contains $\mathbf1$, so the minimum exists. We set $E_\emptyset=0$, and when $\bw_0\in A$, the hypothesis $H_A$ is false, so we set $E_A:=+\infty$.

\begin{lemma}\label{lem:profile_evalues}
In the above setting, with the local e-values in~\eqref{eq:local_evalue_change_profile}, $E_A(\bX)$ defined in~\eqref{eq:profile_intersection_evalue} is a valid e-value for $H_A$, for every $A\subseteq\Acal$.
\end{lemma}

\begin{proof}
The claim is immediate for $A=\emptyset$ and vacuous when $\bw_0\in A$. Otherwise, fix a true changepoint configuration $\bxi$ and a distribution $P\in\Pcal_{\bxi}$, and suppose $H_A$ holds. Define
\[
u_i^\star:=\One{\min_{k\in[K]}|i-\xi_k|>h},\qquad i\in[n-1].
\]
For every $\bw\in A$, $\sum_{i=1}^{n-1}w_i u_i^\star=\mathcal{M}(\bw;\bxi,h)>\varepsilon$, so $\bu^\star\in\mathcal U_{A,\varepsilon}$. Consequently, we have that $E_A(\bX)\le\frac1{\sum_{i=1}^{n-1}u^\star_i}\sum_{i=1}^{n-1}u_i^\star e_i(\bX)$.
Moreover, if $u_i^\star=1$, the local null $H_i$ holds, so $\E_{\bX\sim P}[e_i]\le 1$, and consequently,
\[
\E_{\bX\sim P}\left[\frac1{\sum_{i=1}^{n-1}u^\star_i}\sum_{i=1}^{n-1}u_i^\star e_i(\bX)\right]
=\frac1{\sum_{i=1}^{n-1}u^\star_i}\sum_{i=1}^{n-1}u_i^\star\le1.
\]
This proves the result.
\end{proof}

We can therefore apply the e-closure certificate from~\eqref{eq:closure} with these e-values. Since each report contains exactly one action and $E_A\ge E_{\{\bw\}}$ whenever $\bw\in A$, the collection of certified reports simplifies to
\[
\widehat{\Rcal}_\alpha
=\{\{\bw_0\}\}
\cup\left\{\{\bw\}:\bw\in\Acal\setminus\{\bw_0\},\quad
E_{\{\bw\}}(\bX)\ge1/\alpha\right\}.
\]
Any measurable report selected from $\widehat{\Rcal}_\alpha$ attains the alignment guarantee in~\eqref{eq:profile_quality_risk}. The analyst may therefore optimize a secondary objective over the certified profiles to choose the final report. The uniform profile is always admissible and can be returned when no nonuniform profile is certified.

\subsection{Computing e-values}\label{sec:change_profiles_computation}
Since we report only singleton actions, alignment certification requires only checking whether $E_{\{\bw\}}(\bX)\ge 1/\alpha$. For any threshold $t>0$, since $\sum_{i=1}^{n-1}u_i>0$ for every
$\bu\in\mathcal U_{\{\bw\},\varepsilon}$, we have
\begin{equation}\label{eq:profile_fractional_formula}
E_{\{\bw\}}(\bX)\ge t
\quad\Longleftrightarrow\quad
\min_{\bu\in\mathcal U_{\{\bw\},\varepsilon}}
\sum_{i=1}^{n-1}(e_i(\bX)-t)u_i\ge0.
\end{equation}
The optimization on the right can be identified as a \emph{fractional knapsack problem}, which admits an efficient greedy solution; see, for example, \citet[Section~16.2]{cormen1990introduction}.

In particular, let $I_t:=\{i\in[n-1]:e_i(\bX)\le t\}$, and $i_1,\ldots,i_s$ be the indices in $[n-1]\setminus I_t$ with positive weights, ordered so that
\[
\frac{e_{i_1}(\bX)-t}{w_{i_1}} \le\cdots\le \frac{e_{i_s}(\bX)-t}{w_{i_s}}.
\]
Write $S_0=\sum_{i\in I_t}w_i$ and
$S_j=S_0+\sum_{\ell=1}^j w_{i_\ell}$ for $j\in[s]$. If $S_0\ge\varepsilon$, an optimizer is given by $\hat{u}_i=\One{i\in I_t}$. Otherwise, writing $j_\star=\min\{j\in[s]:S_j\ge\varepsilon\}$, an optimizer is given by
\[
\hat{u}_i=
\begin{cases}
1, & i\in I_t\cup\{i_1,\ldots,i_{j_\star-1}\},\\[3pt]
\displaystyle\frac{\varepsilon-S_{j_\star-1}}{w_{i_{j_\star}}},
& i=i_{j_\star},\\[6pt]
0, & \text{otherwise}.
\end{cases}
\]
Consequently, once the local e-values are computed, the e-closure certificate can be evaluated in $O(n\log n)$ time by sorting indices in $[n-1]\setminus I_t$, without enumerating all possible changepoint configurations. 
 \subsection{Numerical experiments}\label{sec:profile_numerical}

\subsubsection{Change profiles for the MNIST digit-shift experiment}
We first demonstrate change profile reporting using the MNIST dataset. Specifically, we simulate a sequence of $n=1000$ MNIST images with four changes at $\bxi=(200,400,600,800)$, in which the five successive segments consist of i.i.d.\ samples drawn from the digit classes $1,7,3,8$, and $5$, respectively. We first train a classifier on an independent labeled training dataset to distinguish between the different digit classes and use the rank-based statistic $T_{W,\lfloor m/2\rfloor}$ from Appendix~\ref{sec:rank_window_scores}, with $W=[l_i,r_i-1]$ and $m=r_i-l_i+1$, to construct the local e-value $e_i$ via~\eqref{eq:local_evalue_change_profile}. In this experiment, we take $h=50,~\varepsilon=0.05$ and $\alpha=0.1$.

The analyst first obtains an initial estimate of the changepoints $\hat\bxi$ (with $\hat{K}$ being the corresponding estimate of the changepoint count) using a penalized kernel-based segmentation procedure. Then, for a given $s>0$, we consider the change profile
\begin{equation}\label{eq:candidate_change_profile}
    w_{i}^{(s)}=
\frac{\sum_{k=1}^{\hat K}\phi\left(\frac{i-\hat\xi_k}{s}\right)}
{\sum_{j=1}^{n-1}\sum_{k=1}^{\hat K}\phi\left(\frac{j-\hat\xi_k}{s}\right)},
\qquad i\in[n-1],
\end{equation}
where $\phi$ denotes the standard normal density. Here $s$ characterizes the spread of the change profile, with larger values of $s$ yielding change profiles closer to uniformity. Further, we write $\widehat\varepsilon(s)$ for the smallest tolerance at which $\bw^{(s)}$ is certified. Given a tolerance $\varepsilon$, we select the smallest candidate $s$ for which $\bw^{(s)}$ is certified at tolerance $\varepsilon$, and report the uniform profile if no such $s$ exists or if $\hat K=0$.

\begin{figure}[t]
\centering
\includegraphics[width=\linewidth]{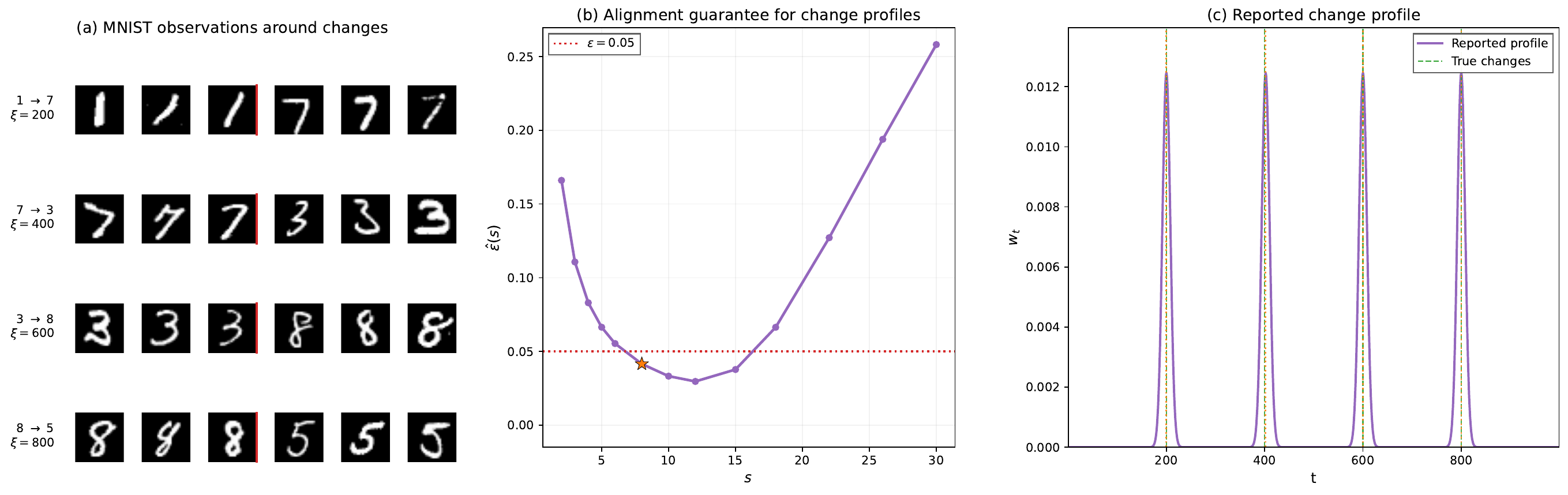}
\caption{Change-profile alignment certificates on MNIST digit shifts: panel~(a) shows representative observations around the four true changepoints, panel~(b) plots the smallest certifiable tolerance against $s$, and panel~(c) shows the reported change profile at $\varepsilon=0.05$, with true changepoints marked by vertical lines.}
\label{fig:profile_simulation}
\end{figure}

Figure~\ref{fig:profile_simulation} illustrates our findings. Panel~(a) shows representative MNIST images around the true changepoints, while panel~(b) displays $\widehat\varepsilon(s)$ against the profile width $s$. For small values of $s$, the profile concentrates its weight on relatively few locations around the candidate changepoints, limiting the scope for aggregating local evidence and making certification harder. For moderately large values of $s$, we can certify the profiles at smaller tolerances. As $s$ increases further and the profiles approach uniformity, larger tolerances are required for certification. The star in panel~(b) indicates the chosen profile at tolerance $\varepsilon=0.05$. Finally, panel~(c) shows the reported change profile, which closely approximates the true changepoint configuration.

\subsubsection{Change profiles for the sentiment-shift experiment}\label{sec:sst2_change_profile_expt}
\begin{figure}[t]
\centering
\includegraphics[width=0.65\linewidth]{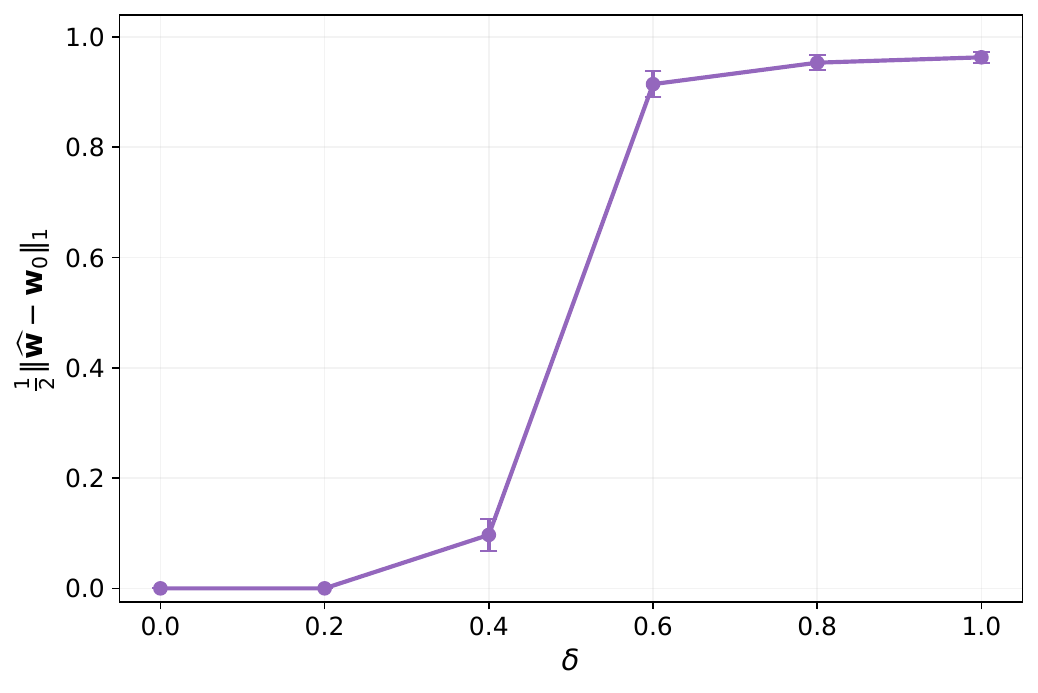}
\caption{Average TV distance of the reported change profiles from the uniform profile $\bw_0$ against signal strength $\delta$, along with standard error bars. As $\delta$ increases, the reported profiles become progressively more nonuniform.}
\label{fig:sentiment_profile_distance}
\end{figure}
We next consider the SST-2 dataset~\citep{socher2013recursive} and construct change profiles for localizing sentiment shifts. In particular, we simulate a sequence of $n=2000$ reviews with four segment boundaries at $(400,800,1200,1600)$. For a given $\delta\in[0,1]$ and $k\in\{1,\ldots,5\}$, each review in the $k$-th segment is positive with probability
\[
\mu_k(\delta)=\frac{1}{2}+\frac{(-1)^{k-1}\delta}{2},
\]
and negative otherwise. Reviews are sampled independently with replacement from the corresponding positive and negative review pools. We interpret $\delta$ as the signal strength: it measures the difference in the proportion of positive reviews between successive segments, with $\delta=0$ corresponding to no distributional changes. We use a pretrained DistilBERT model fine-tuned for sentiment classification~\citep{sanh2019distilbert}, taking the predicted probability of positive sentiment as the scalar measurement for the local e-value construction in the same manner as in the MNIST experiment. Finally, we take $h=100$, $\varepsilon=0.1$, and $\alpha=0.1$, vary $\delta\in\{0,0.2,0.4,0.6,0.8,1\}$, and repeat the experiment $100$ times for each value of $\delta$.

\begin{figure}[t]
\centering
\includegraphics[width=\linewidth]{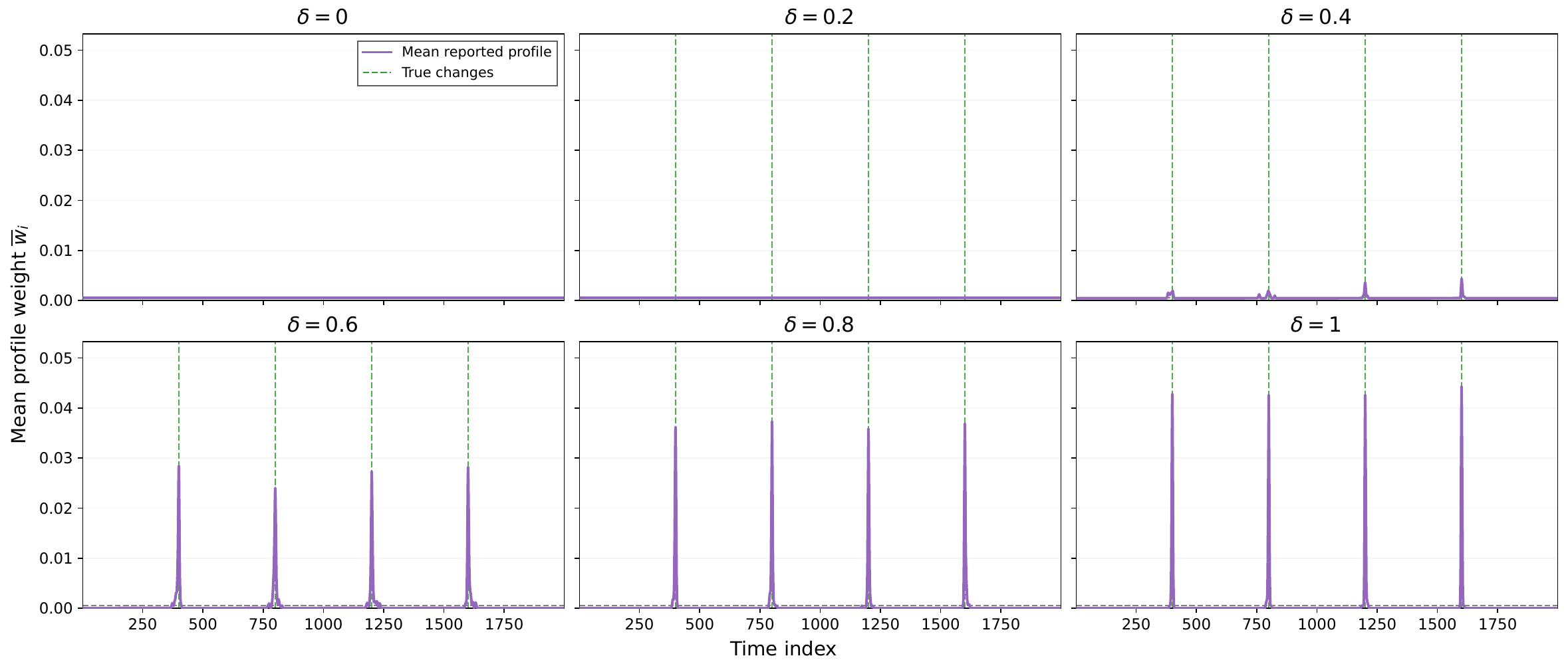}
\caption{Average reported change profiles for different strengths of sentiment shifts, with the vertical dashed lines marking the true changepoints. As $\delta$ increases, the peaks near the true changes become sharper, indicating stronger evidence for change localization.}
\label{fig:sentiment_averaged_profiles}
\end{figure}

We follow the approach taken in the MNIST experiment: we first obtain an initial estimate of the changepoints using a penalized kernel-based segmentation procedure and construct change profiles as in~\eqref{eq:candidate_change_profile} for different values of $s$. Finally, we choose the smallest $s$ for which the corresponding change profile is certified at tolerance $\varepsilon$ and report the uniform profile if no candidate is certified or if no changepoints are estimated.

To investigate how informative the reported change profiles are, we consider their total variation (TV) distance from the uniform profile, given by
\[
{\rm d}_{\rm TV}(\widehat{\bw},\bw_0)
=\frac{1}{2}\sum_{i=1}^{n-1}
\left|\widehat w_i-\frac{1}{n-1}\right|.
\]
Recall that change profiles are probability vectors, so the TV distance is a natural measure of their deviation from uniformity. In Figure~\ref{fig:sentiment_profile_distance}, we display the TV distance averaged across $100$ repetitions, along with the corresponding Monte Carlo standard errors. As the sentiment shifts become stronger (i.e., as $\delta$ increases), the reported profiles deviate increasingly from the uniform profile and localize the changes accurately.

In Figure~\ref{fig:sentiment_averaged_profiles}, we plot the change profiles averaged across the $100$ repetitions at each value of $\delta$. These plots illustrate how, as the sentiment shifts become stronger, the reported profiles progressively concentrate their weight around the true changepoints.

\section{Discussion}\label{sec:discussion}

In this work, we developed a unified framework for changepoint reporting that accommodates a broad range of inferential targets. After formulating the reporting problem as a multiple testing problem, we utilized the e-closure principle from \cite{xu2025bringing} to give a general algorithm for constructing changepoint reports with finite-sample statistical guarantees. Beyond the three reporting tasks studied in detail in this work, the flexibility of our framework provides a promising starting point for exploring many other useful changepoint reporting tasks.

For instance, as an extension of the task of change-region localization, the practitioner may also be interested in certifying the number of changes within each reported region. This is particularly relevant when several changes occur in close proximity, making it difficult to isolate them individually. It would be interesting to develop computationally efficient methods that simultaneously certify the presence and number of changes in small regions.

Often, we have additional structural information about the changes. A natural question is whether we can exploit such information to make more useful changepoint reports. For instance, consider the problem of bump detection, where the observed data temporarily deviate from a baseline distribution before returning to it. In such settings, rather than localizing individual changepoints, the practitioner may be more interested in identifying the full periods of deviation from the baseline. Understanding how such structural information can be incorporated into the design of more useful changepoint reports is an interesting avenue for future work.

\section*{Acknowledgments}
The authors acknowledge funding from NSF DMS-2610252. An AI model was used during the preparation of this manuscript to assist with language editing, presentation, and coding. The authors have carefully reviewed the manuscript and take full responsibility for its technical content and conclusions.

\bibliographystyle{apalike}
\bibliography{bibliography}

\appendix

\section{Distribution-free change-region localization}
\label{app:df_change_regions}

In Section~\ref{sec:change_regions}, we developed e-closure certificates for change-region localization under the Gaussian mean-shift model. Here, we revisit the same task but, instead of assuming a Gaussian mean-shift model, we work under Assumption~\ref{ass:exchangeability} from Section~\ref{sec:change_profiles}. That is, we assume independence across the true segments and exchangeability of the observations within each segment, but do not assume any further knowledge about the observation space or the distributions of individual segments. A similar distribution-free approach to change-region localization has also been studied by \citet{davis2026optimal,jang2024fast}, although they did not specifically refer to this task as change-region localization in their work.

As noted in \Cref{task:change_regions}, change-region localization is an example of changepoint reporting: the action space $\Acal$ is as given in~\eqref{eq:spaces_change_region}, the reporting rule is given by some $\Rcal\subseteq 2^{\Acal}$, and reporting a window $W=[s,t]$ asserts the presence of at least one changepoint between indices $s$ and $t$. Therefore, the null hypothesis associated with a window $W$ is given by
\[
H_W: W\cap\{\xi_1,\ldots,\xi_K\}=\emptyset,
\]
or equivalently, that the observation block $(X_s,\ldots,X_{t+1})$ lies within a true segment and hence is exchangeable. We consider both the FDP and FWE losses to evaluate the analyst's report and follow the e-closure recipe from Section~\ref{sec:eclosure_recipe} to construct reports with valid risk control. Below, we give a simple framework to construct intersection e-values for $H_A=\bigcap_{W\in A}H_W$ for each $A\subseteq\Acal$, exploiting the aforementioned exchangeability structure.

\subsection{A distribution-free framework for intersection e-value construction}
\label{sec:window_scores_reference}

The analyst first defines, for each $W\in\Acal$, a nonnegative score $S_W(\bX)$, with smaller values indicating stronger evidence against the null hypothesis $H_W$. For instance, one may use a permutation $p$-value for testing exchangeability of $(X_s,\ldots,X_{t+1})$ as the corresponding window score for $W=[s,t]$. We write $\bS(\bX):=(S_W(\bX):W\in\Acal)$ for the collection of all observed window scores.

With these scores defined, a natural approach is to report windows with scores below some appropriate threshold. But how do we select the threshold to ensure FDR or FWER control? When the analyst's reports are evaluated using the FDP loss, each false assertion contributes only $1/|R|$ to the loss for a nonempty report $R$. Therefore, for FDR control, given $c>0$, we consider reports $R\in\Rcal$ satisfying
\begin{equation}\label{eq:FDR_report_rule}
S_W(\bX)\le |R|c
\qquad\text{for every }W\in R,
\end{equation}
and then choose $c$ appropriately. For FWER control, since any false assertion incurs a loss of one, we instead consider reports $R\in\Rcal$ satisfying
\begin{equation}\label{eq:FWER_report_rule}
S_W(\bX)\le c
\qquad\text{for every }W\in R.
\end{equation}
For both criteria, we adopt the convention that $c=0$ allows only the empty report.

The remaining task is to calibrate $c$ to obtain appropriate cutoffs $\widehat c_{\rm FDR}$ and $\widehat c_{\rm FWER}$. To that end, the analyst defines a reference distribution $P_{\mathrm{ref}}$ from which one can draw a reference sequence $\bZ^{\mathrm{ref}}=(Z_1^{\mathrm{ref}},\ldots,Z_n^{\mathrm{ref}})$ and construct the corresponding collection of reference scores $\bS(\bZ^{\mathrm{ref}})$. The role of the reference distribution is to reproduce the joint distribution of the null window scores without knowing the true changepoint configuration or the segment distributions. Formally, we require the following condition, imposed jointly on the window scores and the reference distribution.

\begin{assumption}\label{ass:joint_reference}
For every $\bxi\in\Tcal$ and $P\in\Pcal_{\bxi}$, if $\bX\sim P$ and $\bZ^{\mathrm{ref}}\sim P_{\mathrm{ref}}$, then
\begin{equation}\label{eq:joint_reference}
(S_W(\bX):W\in N(\bxi;P))
\overset{d}{=}
(S_W(\bZ^{\mathrm{ref}}):W\in N(\bxi;P)).
\end{equation}
\end{assumption}

Note that valid $p$-values for testing exchangeability within individual windows do not by themselves guarantee~\eqref{eq:joint_reference}, particularly when the windows are allowed to overlap. In Section~\ref{sec:score_design}, we give a construction of window scores and a reference distribution satisfying Assumption~\ref{ass:joint_reference}. Before that, we demonstrate how these two components lead to valid intersection e-values.

\subsubsection{FDR control}
\label{sec:df_fdr_framework}

In order to compute $\hat{c}_{\rm FDR}$, we first construct an upper bound on the FDP loss of any report satisfying~\eqref{eq:FDR_report_rule} for a given $c>0$. Let $L:=\max_{R\in\Rcal}|R|$ be the largest allowable report size, and assume without loss of generality that $L\ge1$ (otherwise, only the empty report is allowable). For $c>0$ and $s\ge0$, define
\[
a_c(s):=\max_{1\le k\le L}
\frac{\One{s\le kc}}{k},
\]
and set $a_0(s):=0$. If a window with score $s$ is included in a report of size $k$ satisfying~\eqref{eq:FDR_report_rule}, then $s\le kc$ and hence $a_c(s)\ge1/k$. Therefore, $a_c(s)$ bounds the contribution of a window with score $s$ to the FDP loss when the corresponding assertion is false.

For a nonnegative score vector $\mathbf{s}=(s_W:W\in\Acal)$ and any collection of windows $A\subseteq\Acal$, define
\begin{equation}\label{eq:fdp_bound}
\overline{\mathrm{FDP}}_c(\mathbf{s};A)
:=
\left(
\max_{R'\in\Rcal}
\sum_{W\in R'\cap A}a_c(s_W)
\right)\wedge1,
\end{equation}
where $x\wedge y:=\min\{x,y\}$. For brevity, we also write
$\overline{\mathrm{FDP}}_c(\mathbf{s})
:=\overline{\mathrm{FDP}}_c(\mathbf{s};\Acal)$.
Note that the maximum in~\eqref{eq:fdp_bound} is taken over all allowable reports, including those that do not satisfy~\eqref{eq:FDR_report_rule}. The following lemma establishes that $\overline{\mathrm{FDP}}$ upper bounds the FDP loss.

\begin{lemma}\label{lem:fdp_bound}
Fix $c>0$. For any report $R\in\Rcal$ satisfying~\eqref{eq:FDR_report_rule},
\[
\ell_{\rm FDP}(R,A)
\le
\overline{\mathrm{FDP}}_c(\bS(\bX);A)
\qquad\text{for every }A\subseteq\Acal.
\]
\end{lemma}

\begin{proof}
The claim is immediate for $R=\emptyset$. Otherwise, put $k=|R|$. Since each reported window satisfies $a_c(S_W(\bX))\ge1/k$, we have
\[
\frac{|R\cap A|}{k}
\le
\sum_{W\in R\cap A}a_c(S_W(\bX))
\le
\max_{R'\in\Rcal}
\sum_{W\in R'\cap A}a_c(S_W(\bX)).
\]
Since the FDP is at most one, clipping the right-hand side at one preserves the inequality.
\end{proof}

The bound $\overline{\mathrm{FDP}}_c(\bS(\bX);A)$ depends on the data only through the scores indexed by $A$. Under the intersection null $H_A$, all these windows are change-free. Consequently, Assumption~\ref{ass:joint_reference} gives, for any fixed $c\ge0$, under the null $H_A$,
\[
\overline{\mathrm{FDP}}_c(\bS(\bX);A)
\overset{d}{=}
\overline{\mathrm{FDP}}_c(\bS(\bZ^{\mathrm{ref}});A)
\le
\overline{\mathrm{FDP}}_c(\bS(\bZ^{\mathrm{ref}})).
\]
The final quantity involves reference scores from all windows in $\Acal$ and can be simulated without knowing the true changepoint configuration. We therefore use it to calibrate $c$. In particular, we fix a finite grid $\Ccal\subset(0,\infty)$ and draw $B\ge1$ independent reference sequences $\bZ^{(1)},\ldots,\bZ^{(B)}\sim P_{\mathrm{ref}}$, independently of $\bX$. For a target level $\alpha\in(0,1)$, define
\begin{equation}\label{eq:reference_calibration}
\widehat c_{\mathrm{FDR}}
:=
\max\left(
\{0\}\cup
\left\{c\in\Ccal:
\frac{
1+\sum_{b=1}^B
\overline{\mathrm{FDP}}_c(\bS(\bZ^{(b)}))
}{B+1}
\le\alpha
\right\}
\right).
\end{equation}
Thus, we choose the largest value in the grid at which the adjusted empirical average of the FDP bounds is at most $\alpha$, or zero if no positive value qualifies. The additional $1$ in the numerator accounts for the largest possible contribution of a fresh reference draw to this average.

The grid and the score functions are fixed independently of the observed data and the reference draws. If these components are learned using independent training data, we require the assumptions to hold conditionally on the training data. In that case, the arguments below apply conditionally and hence marginally as well.

Since $c\mapsto\overline{\mathrm{FDP}}_c(\cdot)$ is nondecreasing, takes values in $[0,1]$, and equals zero at $c=0$, the conformal risk control argument of~\citet[Theorem~1]{angelopoulos2024conformal}, applied to the grid in decreasing order, gives
\begin{equation}\label{eq:reference_risk_control}
\E\left[
\overline{\mathrm{FDP}}_{\widehat c_{\mathrm{FDR}}}
(\bS(\bZ^{(0)}))
\right]
\le\alpha,
\end{equation}
where $\bZ^{(0)}\sim P_{\mathrm{ref}}$ is a fresh reference sequence independent of the calibration draws.

Assumption~\ref{ass:joint_reference} enables us to transfer this expectation bound to any collection of null windows. Accordingly, for each $A\subseteq\Acal$, define the intersection e-value
\begin{equation}\label{eq:window_fdr_evalue}
E_A^{\mathrm{FDR}}
:=
\frac{
\overline{\mathrm{FDP}}_{\widehat c_{\mathrm{FDR}}}
(\bS(\bX);A)
}{\alpha}.
\end{equation}
The following theorem verifies their validity and characterizes the resulting e-closure certificate.

\begin{theorem}\label{thm:report_fdr}
Under Assumption~\ref{ass:joint_reference}, $E_A^{\mathrm{FDR}}$ is a valid e-value for $H_A$ for every $A\subseteq\Acal$. Moreover, if $\widehat c_{\mathrm{FDR}}>0$, a report $R\in\Rcal$ satisfies the e-closure certificate~\eqref{eq:closure} for the FDP loss if and only if
\begin{equation}\label{eq:calibrated_FDR_report}
S_W(\bX)\le |R|\widehat c_{\mathrm{FDR}}
\qquad\text{for every }W\in R.
\end{equation}
When $\widehat c_{\mathrm{FDR}}=0$, only the empty report is certified. Consequently, any measurable report selected from the collection of certified reports controls FDR at level $\alpha$.
\end{theorem}

\begin{proof}
Fix $\bxi\in\Tcal$, $P\in\Pcal_{\bxi}$, and $A\subseteq N(\bxi;P)$. Since the calibration draws are independent of both $\bX$ and $\bZ^{(0)}$, Assumption~\ref{ass:joint_reference} and~\eqref{eq:reference_risk_control} give
\[
\begin{aligned}
\E\left[
\overline{\mathrm{FDP}}_{\widehat c_{\mathrm{FDR}}}
(\bS(\bX);A)
\right]
&=
\E\left[
\overline{\mathrm{FDP}}_{\widehat c_{\mathrm{FDR}}}
(\bS(\bZ^{(0)});A)
\right]\\
&\le
\E\left[
\overline{\mathrm{FDP}}_{\widehat c_{\mathrm{FDR}}}
(\bS(\bZ^{(0)}))
\right]
\le\alpha.
\end{aligned}
\]
Dividing by $\alpha$ proves e-value validity. 

We next establish the equivalence between the e-closure certificate and~\eqref{eq:calibrated_FDR_report}. Suppose first that $\widehat c_{\mathrm{FDR}}>0$. Lemma~\ref{lem:fdp_bound} ensures that any report satisfying~\eqref{eq:calibrated_FDR_report} satisfies the e-closure certificate. Conversely, suppose a nonempty report $R\in\Rcal$ satisfies the e-closure certificate. For each $W\in R$, taking $A=\{W\}$ in~\eqref{eq:closure} gives
\[
\frac{1}{|R|}
\le
\alpha E_{\{W\}}^{\mathrm{FDR}}
=
\overline{\mathrm{FDP}}_{\widehat c_{\mathrm{FDR}}}
(\bS(\bX);\{W\})
=
a_{\widehat c_{\mathrm{FDR}}}(S_W(\bX)).
\]
By the definition of $a_c$, there must exist some $k\le |R|$ such that
$S_W(\bX)\le k\widehat c_{\mathrm{FDR}}
\le |R|\widehat c_{\mathrm{FDR}}$,
which establishes~\eqref{eq:calibrated_FDR_report}. When $\widehat c_{\mathrm{FDR}}=0$, all the intersection e-values are zero, and hence only the empty report is certified. Finally, the FDR guarantee is an immediate consequence of Theorem~\ref{thm:closure}.
\end{proof}

An important consequence of Theorem~\ref{thm:report_fdr} is that, despite there being exponentially many intersection hypotheses, the e-closure certificate can be evaluated simply by checking~\eqref{eq:calibrated_FDR_report} for each reported window.

If $\widehat c_{\mathrm{FDR}}>0$, one can search for a report of maximum cardinality by considering each feasible positive cardinality $k$ and checking whether a report of size $k$ can be formed from the windows with scores at most $k\widehat c_{\mathrm{FDR}}$. Once $\widehat c_{\mathrm{FDR}}$ has been computed, the analyst may follow this approach or optimize another secondary objective over the certified reports.

\subsubsection{FWER control}
\label{sec:df_fwer_framework}

We next construct intersection e-values for FWER control using the same window scores and reference distribution. As in the FDR construction, we first bound the FWE loss of reports satisfying~\eqref{eq:FWER_report_rule}. For $c>0$, define
\[
\overline{\mathrm{FWE}}_c(\mathbf{s};A)
:=
\One{\min_{W\in A}s_W\le c},
\]
with the minimum over an empty collection interpreted as $+\infty$, and set $\overline{\mathrm{FWE}}_0(\mathbf{s};A):=0$. For brevity, we also write
$\overline{\mathrm{FWE}}_c(\mathbf{s})
:=\overline{\mathrm{FWE}}_c(\mathbf{s};\Acal)$. If every window in a report $R$ has a score at most $c$, then
\[
\ell_{\rm FWE}(R,A)
=
\One{R\cap A\ne\emptyset}
\le
\overline{\mathrm{FWE}}_c(\bS(\bX);A)
\qquad\text{for every }A\subseteq\Acal.
\]
Thus, $\overline{\mathrm{FWE}}_c(\bS(\bX);A)$ bounds the FWE loss for any report satisfying~\eqref{eq:FWER_report_rule}. Using the reference sequences $\bZ^{(1)},\ldots,\bZ^{(B)}$ and the finite grid $\Ccal$, we define
\begin{equation}\label{eq:fwer_reference_calibration}
\widehat c_{\mathrm{FWER}}
:=
\max\left(
\{0\}\cup
\left\{c\in\Ccal:
\frac{
1+\sum_{b=1}^B
\overline{\mathrm{FWE}}_c(\bS(\bZ^{(b)}))
}{B+1}
\le\alpha
\right\}
\right).
\end{equation}
Since the functions $\overline{\mathrm{FWE}}_c$ satisfy the same monotonicity and boundedness properties as $\overline{\mathrm{FDP}}_c$, the conformal risk control argument again gives
\begin{equation}\label{eq:reference_FWEI_control}
\E\left[
\overline{\mathrm{FWE}}_{\widehat c_{\mathrm{FWER}}}
(\bS(\bZ^{(0)}))
\right]
\le\alpha,
\end{equation}
where $\bZ^{(0)}\sim P_{\mathrm{ref}}$ is a fresh reference sequence independent of the calibration draws. Consequently, following the same approach as for FDR control, we define the intersection e-values
\begin{equation}\label{eq:window_fwer_evalue}
E_A^{\mathrm{FWER}}
:=
\frac{
\overline{\mathrm{FWE}}_{\widehat c_{\mathrm{FWER}}}
(\bS(\bX);A)
}{\alpha},
\qquad A\subseteq\Acal.
\end{equation}
The following theorem verifies their validity and characterizes the reports certified by e-closure.

\begin{theorem}\label{thm:window_fwer}
Under Assumption~\ref{ass:joint_reference}, $E_A^{\mathrm{FWER}}$ is a valid e-value for $H_A$ for every $A\subseteq\Acal$. Moreover, if $\widehat c_{\mathrm{FWER}}>0$, a report $R\in\Rcal$ satisfies the e-closure certificate~\eqref{eq:closure} for the FWE loss if and only if
\begin{equation}\label{eq:calibrated_FWER_report}
S_W(\bX)\le\widehat c_{\mathrm{FWER}}
\qquad\text{for every }W\in R.
\end{equation}
When $\widehat c_{\mathrm{FWER}}=0$, only the empty report is certified. Consequently, any measurable report selected from the collection of certified reports controls FWER at level $\alpha$.
\end{theorem}

\begin{proof}
Following the same argument as in the proof of Theorem~\ref{thm:report_fdr}, for any $\bxi\in\Tcal$, $P\in\Pcal_{\bxi}$, and $A\subseteq N(\bxi;P)$, we obtain
\[
\begin{aligned}
\E\left[
\overline{\mathrm{FWE}}_{\widehat c_{\mathrm{FWER}}}
(\bS(\bX);A)
\right]
&=
\E\left[
\overline{\mathrm{FWE}}_{\widehat c_{\mathrm{FWER}}}
(\bS(\bZ^{(0)});A)
\right]\\
&\le
\E\left[
\overline{\mathrm{FWE}}_{\widehat c_{\mathrm{FWER}}}
(\bS(\bZ^{(0)}))
\right]
\le\alpha.
\end{aligned}
\]
Dividing by $\alpha$ establishes e-value validity.

Next, suppose that $\widehat c_{\mathrm{FWER}}>0$. If $R$ satisfies~\eqref{eq:calibrated_FWER_report}, then
\[
\ell_{\rm FWE}(R,A)
\le
\overline{\mathrm{FWE}}_{\widehat c_{\mathrm{FWER}}}
(\bS(\bX);A)
=
\alpha E_A^{\mathrm{FWER}}
\qquad\text{for every }A\subseteq\Acal.
\]
Hence, the e-closure certificate holds. Conversely, taking $A=\{W\}$ for any $W\in R$ in~\eqref{eq:closure} gives
\[
1
\le
\alpha E_{\{W\}}^{\mathrm{FWER}}
=
\One{S_W(\bX)\le\widehat c_{\mathrm{FWER}}},
\]
which establishes~\eqref{eq:calibrated_FWER_report}. When $\widehat c_{\mathrm{FWER}}=0$, all the intersection e-values are zero, so only the empty report is certified. Finally, the FWER guarantee follows from Theorem~\ref{thm:closure}.
\end{proof}

Thus, under FWER control, the collection of windows that can be reported is determined by a single calibrated threshold. Any allowable collection of windows satisfying~\eqref{eq:calibrated_FWER_report} is certified. In particular, if the reported windows are pairwise disjoint, then with probability at least $1-\alpha$, each reported window contains a distinct changepoint. Overlapping windows are also permitted whenever allowed by $\Rcal$; disjointness is not required for either of our error control guarantees.

\subsection{Designing the window scores and reference distribution}
\label{sec:score_design}

We now give a simple and practically efficient construction of the window scores and reference distribution that jointly satisfy Assumption~\ref{ass:joint_reference}. 

\subsubsection{Rank-based window scores}\label{sec:rank_window_scores}

Let $g:\Xcal\to\R$ be a fixed measurable function, and write $Y_i=g(X_i)$. For real-valued observations, one may simply take $g(x)=x$. For more complex observation spaces, $g$ may be learned from independent training data and then held fixed while calibrating.

For a window $W=[s,t]$, consider the observation block $(Y_s,\ldots,Y_{t+1})$, of length $m=t-s+2$. In the absence of ties, define the normalized ranks $\br_W=(r_{W,1},\ldots,r_{W,m})$ of each observation among this block by
\[
 r_{W,j}
 :=\frac{1}{m}\sum_{i=1}^m
       \One{Y_{s+i-1}\le Y_{s+j-1}},
 \qquad j\in[m].
\]
When ties are possible, we draw $V_1,\ldots,V_n$ independently from $\mathrm{Unif}(0,1)$, independently of the data, and rank the pairs $(Y_i,V_i)$ in lexicographic order. Each $V_i$ is drawn only once and used to compute scores of every window containing observation $i$, so overlapping windows resolve ties consistently.

Let $T_W$ be a fixed statistic of the rank vector, with larger values indicating stronger evidence against exchangeability. For example, for a fixed split $h\in\{1,\ldots,m-1\}$, we may use
\[
 T_{W,h}(\br_W)
 :=\sqrt{\frac{h(m-h)}{m}}
 \left|
 \frac{1}{h}\sum_{j=1}^h r_{W,j}
 -\frac{1}{m-h}\sum_{j=h+1}^m r_{W,j}
 \right|.
\]
Taking $h=\lfloor m/2\rfloor$ compares the two halves of the observation block. Alternatively, a potentially more powerful but computationally more expensive statistic is $T_W(\br_W):=\max_{1\le h<m}T_{W,h}(\br_W)$ that optimizes the difference across all possible split locations. In the latter case, the entire scan is evaluated for every permuted rank vector.

Next, writing $\mathcal S_m$ for the permutations of $[m]$, we define
\[
 \mathcal U_m
 :=\left\{\left(\frac{\pi(1)}{m},\ldots,\frac{\pi(m)}{m}\right):
             \pi\in\mathcal S_m\right\},
\]
to collect all possible rank vectors, and take the window score to be the permutation $p$-value
\begin{equation}\label{eq:rank_window_pvalue}
 S_W(\bX)
 :=\frac{1}{m!}\sum_{\mathbf r\in\mathcal U_m}
       \One{T_W(\mathbf r)\ge T_W(\br_W)}.
\end{equation}
If $W$ contains no changepoint, its associated observations are exchangeable, and $\br_W$ is uniform on $\mathcal U_m$. Hence~\eqref{eq:rank_window_pvalue} is a valid $p$-value.

When $m$ is large, enumeration of all $m!$ permutations is infeasible. However, we can use a Monte Carlo approximation: draw $\pi_{W,1},\ldots,\pi_{W,M}$ independently and uniformly from $\mathcal S_m$, independently of the data, and use
\begin{equation}\label{eq:rank_window_mc}
 S_W(\bX)
 :=\frac{1+\displaystyle\sum_{b=1}^M
 \One{T_W\left(\frac{\pi_{W,b}(1)}{m},\ldots,
                       \frac{\pi_{W,b}(m)}{m}\right)
             \ge T_W(\br_W)}}{M+1}.
\end{equation}
Under $H_W$, the observed rank vector and the $M$ simulated rank vectors are independent and uniformly distributed on $\mathcal U_m$. Thus, the Monte Carlo score is also a valid $p$-value. For each window, we use the same sampled permutations when computing the observed and all reference scores, conditioning on these permutations in the reference calibration.

\subsubsection{Constructing the reference distribution}\label{sec:rank_reference}

We take $P_{\mathrm{ref}}=\mathrm{Unif}(0,1)^{\otimes n}$, i.e., we draw $Z_1^{\mathrm{ref}},\ldots,Z_n^{\mathrm{ref}}$ independently from $\mathrm{Unif}(0,1)$. For each $W=[s,t]$, we compute the ranks of $(Z_s^{\mathrm{ref}},\ldots,Z_{t+1}^{\mathrm{ref}})$ and apply the scoring rule as in~\eqref{eq:rank_window_pvalue} or~\eqref{eq:rank_window_mc}. We write $S_W(\bZ^{\mathrm{ref}})$ for the resulting score. Since $Z_1^{\mathrm{ref}},\ldots,Z_n^{\mathrm{ref}}$ are already univariate observations, we use them in place of the scalar measurements $Y_i$ to simulate the null window scores.

Importantly, all windows within each reference draw use the same sequence $
(Z_1^{\mathrm{ref}},\ldots,Z_n^{\mathrm{ref}})$, so overlapping windows share the corresponding reference observations, just as the observed window scores do. 

\begin{proposition}\label{prop:rank_reference_matching}
Under Assumption~\ref{ass:exchangeability}, the rank-based scores and the reference distribution $P_{\mathrm{ref}}$ from above satisfy Assumption~\ref{ass:joint_reference}.  
\end{proposition}

\begin{proof}
Fix $\bxi\in\Tcal$ and $P\in\Pcal_{\bxi}$. Let $\bQ_k$ and $\bQ_k^{\rm ref}$ denote the rank vectors of $(Y_i,V_i)$ and $Z_i^{\rm ref}$, respectively, within the $k$-th true segment, and write $m_k=\xi_k-\xi_{k-1}$. By segmentwise exchangeability and independence, we have
\[
(\bQ_1,\ldots,\bQ_{K+1})
\overset{d}{=}
(\bQ_1^{\rm ref},\ldots,\bQ_{K+1}^{\rm ref})
\sim\bigotimes_{k=1}^{K+1}\mathrm{Unif}(\mathcal S_{m_k}).
\]
For every $W\in N(\bxi;P)$, the corresponding observation block lies entirely within a true segment. Thus, $\br_W$ is a deterministic function of the rank vector of that segment, obtained by ranking its entries restricted to the observation block. Consequently,
\[
(\br_W:W\in N(\bxi;P))
\overset{d}{=}
(\br_W^{\rm ref}:W\in N(\bxi;P)).
\]
Applying the same scoring functions to these rank vectors yields~\eqref{eq:joint_reference}, as required.
\end{proof}

When the scores are learned on independent training data, the conclusion continues to hold conditionally on the training data. The same reference distribution $P_{\mathrm{ref}}=\mathrm{Unif}(0,1)^{\otimes n}$ works for any fixed nonnegative score that are functions of the within-window ranks.

\subsubsection{Choosing the scalar transformation $g$}
\label{sec:scalar_measurement}

For real-valued observations, we can simply take $g(x)=x$. For more complex observation spaces, the choice of $g$ can be informed by the nature of the distributional changes that the practitioner expects. For instance, when the observations are images or texts and the anticipated changes concern their classes, one can use the output of a classifier trained independently of the observed sequence that distinguishes between their labels.

In particular, suppose there are two classes and write $\widehat p_j(x)$ for the estimated probability of class $j\in\{0,1\}$ given an observation $x$. A natural scalar transformation is $g(x)=\widehat p_1(x)$. To motivate this choice, in a setting with class-conditional densities $f_0$ and $f_1$ and positive class probabilities $\rho_0$ and $\rho_1$, the true posterior class probabilities satisfy
\[
\log\frac{p_1(x)}{p_0(x)}
=
\log\frac{f_1(x)}{f_0(x)}
+
\log\frac{\rho_1}{\rho_0},
\]
where both densities are positive. Thus, ranking the observations according to their true class probabilities is equivalent to ranking them according to the true likelihood ratio $f_1(x)/f_0(x)$.

With more than two classes, this can be extended naturally. Suppose we have $J$ classes. Then, we assign each class a distinct numerical label and take the expected class label under the fitted classifier:
\begin{equation}\label{eq:classifier_scalar_score}
g(x):=\sum_{j=1}^J j\,\widehat p_j(x).
\end{equation}
If the classifier assigns high probability to class $j$, then $g(x)$ is close to $j$, so a transition between well-separated classes can lead to a systematic change in the scalar measurements. This is only a simple recommendation of $g$; the validity of the resulting intersection e-values does not depend on how well $g$ distinguishes the segment distributions, provided it is fixed independently of the observed sequence. The choice of $g$ and the rank statistic $T_W$ instead determines how informative the resulting reports are.

\subsection{Change-region localization on CIFAR-100}

We illustrate distribution-free change-region localization using the CIFAR-100 dataset. We simulate a sequence of $n=1000$ images with four changepoints at $\bxi=(175,435,730,875)$ by independently sampling images from five successive classes: apple, sunflower, bus, television, and dolphin.

We first train a convolutional neural network to distinguish between all $100$ classes using an independent training dataset. To study the effect of classifier quality on the efficiency of resulting changepoint reports, we consider two versions of the classifier, obtained after $5$ and $50$ training epochs, respectively. For each classifier, we use the scalar transformation in~\eqref{eq:classifier_scalar_score}, assigning numerical labels to the classes in alphabetical order. We construct rank-based window scores as in~\eqref{eq:rank_window_pvalue} to construct disjoint-window reports with FDR and FWER control at level $\alpha=0.05$.

\begin{figure}[t]
    \centering
    \includegraphics[width=\textwidth]{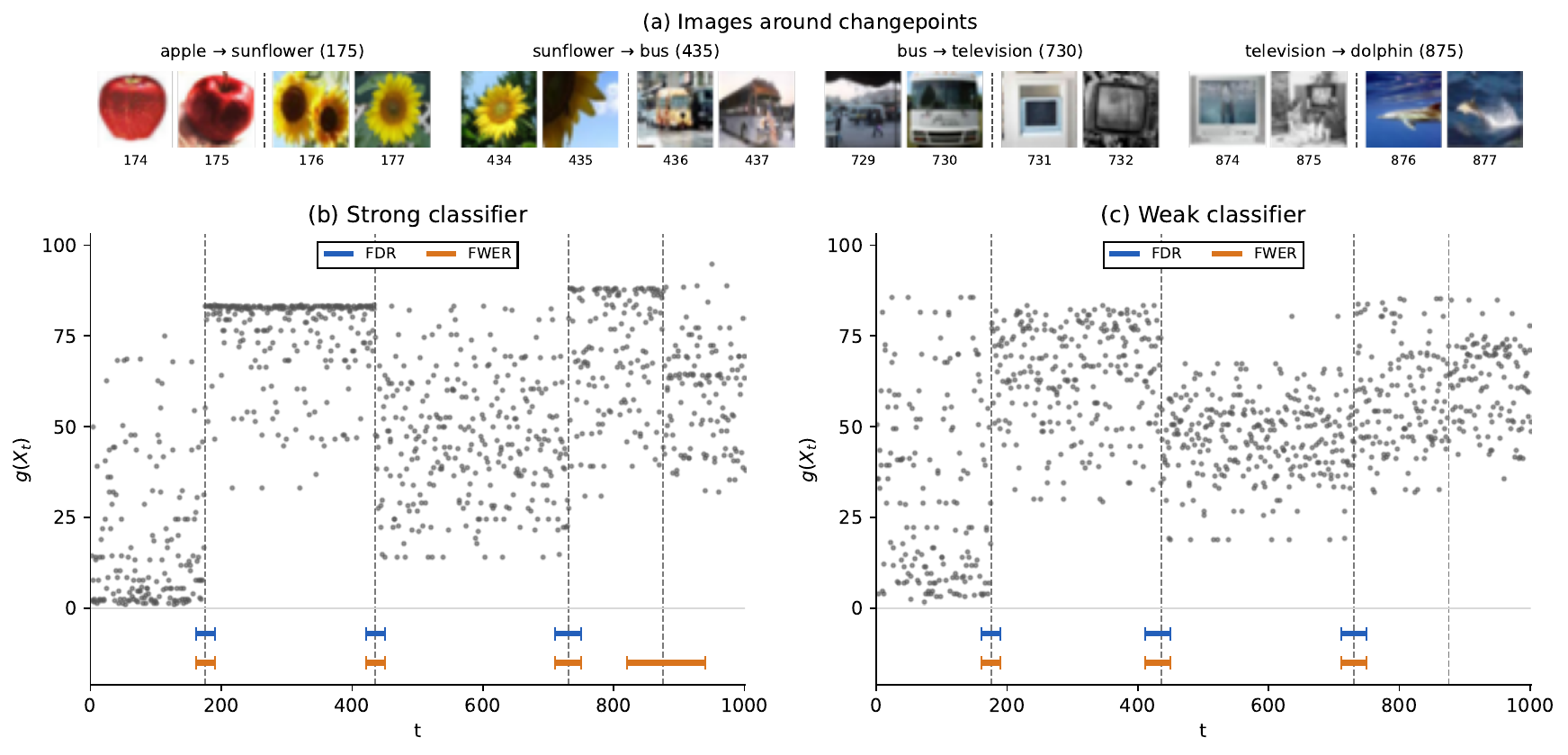}
    \caption{Distribution-free change-region localization on CIFAR-100. Panel~(a) shows representative images around the four true changepoints. Panels~(b) and~(c) display the scalar scores obtained using the stronger and weaker classifiers, respectively. Blue and orange intervals denote the certified regions under FDR and FWER control, respectively, at level $\alpha=0.05$.}
    \label{fig:cifar_change_regions}
\end{figure}

Figure~\ref{fig:cifar_change_regions} illustrates our findings. The scalar scores exhibit more pronounced differences across successive segments for the stronger classifier than for the weaker one. With the stronger classifier, we localize all four changepoints under FWER control, whereas the other three reports localize only the first three changepoints. The scalar scores in the fourth and fifth segments are relatively similar, making the fourth changepoint particularly difficult to localize. All four reports control FDR and FWER at the level $\alpha=0.05$.


\section{Change profiles: optimality guarantees}\label{app:optimal_change_profiles}

In this section, we revisit the distribution-free e-closure certificates for change profile reporting and give a closed-form expression for the optimal change profile. In particular, fix the bandwidth $h$ and the level $\alpha$, and suppose that we are given the local e-values $e_1,\ldots,e_{n-1}$. We study the problem of constructing an optimal change profile based on these e-values. We start by writing
\[
d_i:=e_i-1/\alpha,\qquad
D_+:=\sum_{i=1}^{n-1}(d_i)_+,\qquad
D_-:=\sum_{i=1}^{n-1}(-d_i)_+,
\]
where we recall that $(x)_+=\max\{x,0\}$. By~\eqref{eq:profile_fractional_formula} and using the above notation, a change profile $\bw\in\Acal$ with $\bw\neq\bw_0$ satisfies the e-closure certificate at tolerance $\varepsilon\in(0,1)$ if and only if
\begin{equation}\label{eq:profile_linear_certificate}
\min_{\bu\in\mathcal U_{\{\bw\},\varepsilon}}
\sum_{i=1}^{n-1}d_i u_i\ge 0.
\end{equation}

\begin{theorem}\label{thm:optimal_change_profile}
Suppose $n\ge 3$. There exists no nonuniform change profile satisfying the e-closure certificate at tolerance $\varepsilon\in(0,1)$ if and only if $D_->\varepsilon D_+$. Further, if $0<D_-<D_+$, the change profile defined by
\begin{equation}\label{eq:optimal_change_profile}
w_i^\star=\frac{(d_i)_+}{D_+},\qquad i\in[n-1],
\end{equation}
attains the smallest possible certifiable tolerance among all nonuniform change profiles, given by $\varepsilon^\star=D_-/D_+$.
\end{theorem}

\begin{proof}
First, based on the local e-values, define $\tilde{\bu}\in[0,1]^{n-1}$ as
\[
\tilde{u}_i=
\begin{cases}
1, & d_i\le 0,\\
\varepsilon, & d_i>0.
\end{cases}
\]
Since $\bw^\top\tilde{\bu}\ge\varepsilon$ for any change profile $\bw$ by construction, we have $\tilde{\bu}\in\mathcal U_{\{\bw\},\varepsilon}$. Therefore,
\[
\min_{\bu\in\mathcal U_{\{\bw\},\varepsilon}}
\sum_{i=1}^{n-1}d_i u_i
\le
\sum_{i=1}^{n-1}d_i\tilde{u}_i
=\varepsilon D_+-D_-.
\]
Consequently, if $D_->\varepsilon D_+$, no nonuniform change profile can satisfy the e-closure certificate~\eqref{eq:profile_linear_certificate}.

Conversely, suppose $0\le D_-\le\varepsilon D_+$. If $D_-=0$, then $d_i\ge 0$ for every $i\in[n-1]$, so~\eqref{eq:profile_linear_certificate} holds for every change profile. Otherwise, consider the profile $\bw^\star$ defined in~\eqref{eq:optimal_change_profile}, which is necessarily nonuniform since $D_->0$. For any $\bu\in\mathcal U_{\{\bw^\star\},\varepsilon}$, we have
\begin{align*}
\sum_{i=1}^{n-1}d_i u_i
&=\sum_{i=1}^{n-1}\bigl\{(d_i)_+-(-d_i)_+\bigr\}u_i\\
&=D_+(\bw^\star)^\top\bu
-\sum_{i=1}^{n-1}(-d_i)_+u_i\\
&\ge\varepsilon D_+-D_-\ge 0.
\end{align*}
Thus, $\bw^\star$ satisfies the certificate whenever $0<D_-\le\varepsilon D_+$. This proves the first part. Moreover, since $D_-\le\varepsilon D_+$ is necessary for the existence of a certifiable nonuniform change profile, it follows that $\bw^\star$ attains the minimum certifiable tolerance $D_-/D_+$ whenever $0<D_-<D_+$.
\end{proof}

Theorem~\ref{thm:optimal_change_profile} provides a direct construction of a certified change profile without requiring a preliminary changepoint estimate. Given a tolerance $\varepsilon$, if $D_->\varepsilon D_+$, the analyst must abstain under the proposed certification mechanism. Otherwise, the analyst can report the optimal change profile $\bw^\star$ when $D_->0$, or any change profile when $D_-=0$. This requires only $O(n)$ computation time once the local e-values are obtained.

\subsection{Simultaneous upper confidence bound on misalignment score of change profiles}
The task of change profile reporting can alternatively be formulated by allowing the analyst to report a nonuniform change profile together with its certifiable tolerance, without specifying $\varepsilon$ in advance. Formally, for each $\bw\in\Acal\setminus\{\bw_0\}$, define
\[
\widehat{\varepsilon}(\bw):=
\inf\left(\left\{\varepsilon\in(0,1):
\bw\text{ satisfies~\eqref{eq:profile_linear_certificate}}
\right\}\cup\{1\}\right).
\]
The following proposition establishes that these data-dependent tolerances are simultaneous upper confidence bounds on the misalignment scores of the corresponding profiles.

\begin{proposition}\label{prop:profile_simultaneous_alignment}
Fix $h\in[n-1]$ and $\alpha\in(0,1)$.
Under the assumptions of Section~\ref{sec:change_profiles}, with probability at least $1-\alpha$, we have
\[
\mathcal{M}(\bw;\bxi,h)
\le\widehat{\varepsilon}(\bw)
\quad\text{for every }\bw\in\Acal\setminus\{\bw_0\}.
\]
\end{proposition}

\begin{proof}
We start by defining
\[
I_0:=\{i\in[n-1]:\min_{k\in[K]}|i-\xi_k|>h\},
\]
which collects the indices of all true local nulls. If $I_0=\emptyset$, then $\mathcal{M}(\bw;\bxi,h)=0$ for every change profile $\bw$, so the result holds trivially. Otherwise, by the validity of the local e-values and Markov's inequality, with probability at least $1-\alpha$,
\[
\frac{1}{|I_0|}\sum_{i\in I_0}e_i<1/\alpha.
\]
On this event, consider any nonuniform change profile $\bw$ and any tolerance $\varepsilon<\mathcal{M}(\bw;\bxi,h)$. Taking $u_i^\star=\One{i\in I_0}$, we have $\bw^\top\bu^\star=\mathcal{M}(\bw;\bxi,h)>\varepsilon$, so that $\bu^\star\in\mathcal U_{\{\bw\},\varepsilon}$. Moreover,
\[
\sum_{i=1}^{n-1}d_i u_i^\star
=\sum_{i\in I_0}(e_i-1/\alpha)<0.
\]
Consequently, $\bw$ cannot satisfy~\eqref{eq:profile_linear_certificate} at any tolerance smaller than its misalignment score. Since the above argument holds uniformly over all nonuniform change profiles $\bw$, the desired result follows.
\end{proof}

\subsection{Additional experiments}

\begin{figure}[!t]
\centering
\includegraphics[width=\linewidth]{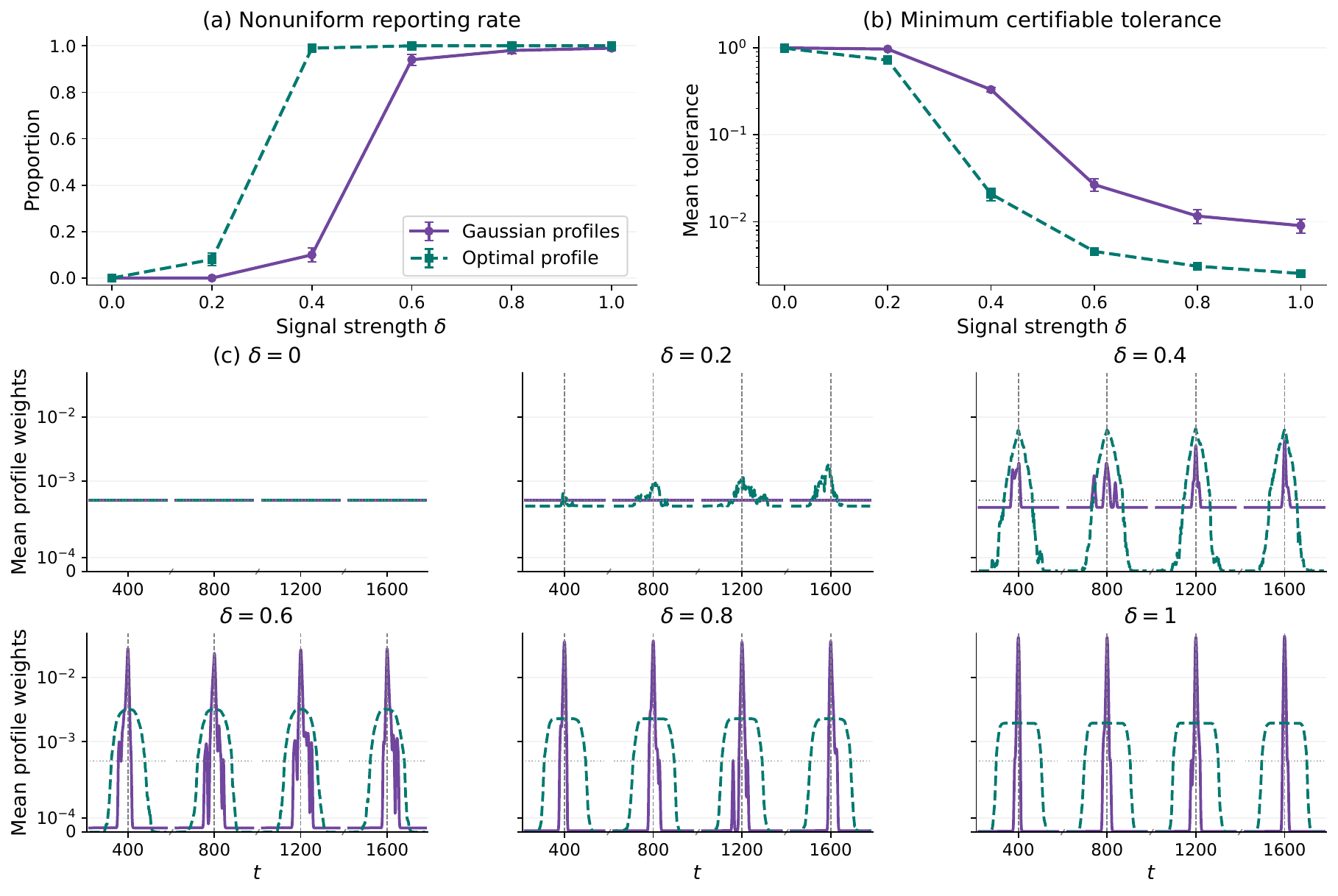}
\caption{Optimal change profiles in the SST-2 experiment, compared with the Gaussian change profiles given in~\eqref{eq:candidate_change_profile}. Panels~(a) and~(b) compare the nonuniform reporting rates and the mean smallest certifiable tolerances, respectively. Panel~(c) shows the averaged profiles reported by the two procedures at each $\delta$, restricted to intervals of radius $120$ around the four changepoint locations for better illustration. At smaller signal strengths, the optimal profile yields nonuniform reports more frequently than the Gaussian profiles.}
\label{fig:sst2_profile_optimality}
\end{figure}

We revisit the sentiment shift experiment in Section~\ref{sec:sst2_change_profile_expt} and use the same local e-value construction to compare the optimal change profile in~\eqref{eq:optimal_change_profile} with the Gaussian profiles considered therein. Panel~(a) of Figure~\ref{fig:sst2_profile_optimality} compares the proportion of nonuniform reports for the two procedures at $\varepsilon=0.1$. While at $\delta=0.2$ we rarely report nonuniform change profiles when restricted to the Gaussian family, the optimal profile construction yields a positive proportion of nonuniform reports. From $\delta=0.4$ onward, the optimal profile construction almost always yields nonuniform reports, whereas the Gaussian family continues to yield relatively few nonuniform reports at $\delta=0.4$.

Panel~(b) compares the smallest certifiable tolerances, averaged across $100$ repetitions, with the Gaussian tolerances $\widehat{\varepsilon}(s)$ minimized over the entire grid of $s$. For each procedure, a tolerance of one is assigned whenever no nonuniform profile is certifiable at any tolerance below one. As expected from the theory, the curve for the optimal profile lies below that for the Gaussian family.

Finally, panel~(c) displays the averaged profiles reported by the two procedures at different signal strengths, zoomed in around the four changepoint locations. The averages include the uniform profile whenever the corresponding procedure abstains. The plot illustrates how the local e-values determine the shape of the optimal change profile. While at $\delta=0.2$ the Gaussian profiles remain nearly uniform on average, the optimal profiles already exhibit peaks around the true changepoints. This difference becomes more pronounced at $\delta=0.4$.

\section{Confidence sets as changepoint reports}
\label{app:confidence_set}

Suppose the practitioner knows that $K=1$, i.e., there is a single changepoint, and wants to construct a confidence set for $\xi$ (we write $\bxi\equiv\xi$ here since there is only one changepoint) under the distribution-free setting from Section~\ref{sec:change_profiles}. In particular, we assume that there exists an unknown $\xi\in[n-1]$ such that
\[
X_1,\ldots,X_\xi\stackrel{\rm iid}{\sim}P_0,
\qquad
X_{\xi+1},\ldots,X_n\stackrel{\rm iid}{\sim}P_1,
\]
where $P_0\neq P_1$ are arbitrary unknown distributions on a general measurable space $\Xcal$, and the two segments are independent. Our goal is to construct a confidence set $\widehat C_{1-\alpha}(\bX)\subseteq[n-1]$ satisfying
\[
\P_{\bX\sim P}(\xi\in\widehat C_{1-\alpha}(\bX))\ge 1-\alpha,
\]
for every $\xi\in[n-1]$ and every distribution $P$ satisfying the aforementioned assumptions at $\xi$.

The \conch{} algorithm of \citet{hore2026conformal} provides a construction of distribution-free confidence sets for $\xi$. Moreover, it admits a universality property: any distribution-free confidence set for $\xi$ under its exchangeability assumption can be written as an instance of the \conch{} algorithm. Interestingly, however, \conch{} can itself be recovered via e-closure certificates with appropriately defined e-values, after expressing confidence set construction as a changepoint reporting task within the framework from Section~\ref{sec:general_framework}. In this section, we formally establish this connection.

\subsection{Confidence sets as a changepoint reporting task}

Suppose that, to define the changepoint reporting task, the practitioner specifies the following three components:
\begin{itemize}
    \item \textbf{Action space:} Let $\Acal=[n-1]$, where taking action $t$ is interpreted as asserting that there is no distributional change at $t$, i.e., $t\simeq_P\xi$ if and only if $t\neq\xi$. Consequently, we have $N(\xi;P)=\{\xi\}$, that is, the set of false assertions contains only the true changepoint.

    \item \textbf{Reporting rule:} Next, suppose $\Rcal=2^\Acal$, allowing the analyst to rule out any collection of candidate changepoint locations. Given a report $R$, we interpret its complement $\Acal\setminus R$ as a confidence set for $\xi$.

    \item \textbf{Distributional family:} Finally, for each $t\in[n-1]$, the distributional family is given by $\Pcal_t=\bigl\{P_0^{\otimes t}\otimes P_1^{\otimes(n-t)}:P_0\neq P_1\bigr\}$, where $P_0$ and $P_1$ may be any probability distributions on $\Xcal$.
\end{itemize}
Further, the practitioner evaluates the changepoint reports via the FWE loss $\ell_{\rm FWE}$; the corresponding risk control given in~\eqref{eq:goal} reduces to
\[
\E_{\bX\sim P}
[\ell_{\rm FWE}(\widehat R_\alpha,N(\xi;P))]
=\P_{\bX\sim P}(\xi\in\widehat R_\alpha)
\le\alpha,
\]
as required. Consequently, any report $\widehat R_\alpha$ satisfying this risk control yields a $(1-\alpha)$-confidence set $\widehat C_{1-\alpha}:=\Acal\setminus\widehat R_\alpha$ for the true changepoint.

\subsection{Recovering \conch{} via e-closure certificates}

We follow the approach taken in Section~\ref{sec:eclosure_recipe}: first, with each action $t\in\Acal$, we associate the null hypothesis $H_t:\xi=t$. Since we know that $K=1$, the intersection null $H_A=\bigcap_{t\in A}H_t$ cannot hold whenever $|A|\ge 2$. This simplifies our task: we only need to construct nontrivial e-values for each $H_t$, $t\in[n-1]$.

To construct these e-values, we use the two constituent components of \conch{} from \citet{hore2026conformal}. First, they define $S:\Xcal^n\to\R^{n-1}$ as a changepoint plausibility score, where $S_t(\bX)$ quantifies the plausibility of a change at $t$. Next, for each $t\in[n-1]$, they define $\Pi_t$ as the collection of permutations that permute the observations within the segments to the left and to the right of $t$, without mixing observations across the segments. Finally, to test $H_t$, \conch{} defines the conformal $p$-value given by
\[
p_t=
\frac{1}{|\Pi_t|}
\sum_{\pi\in\Pi_t}
\One{S_t(\pi(\bX))\le S_t(\bX)}.
\]
By the invariance of the joint distribution under permutations in $\Pi_t$ under $H_t$, it follows that $p_t$ is a valid p-value for $H_t$. Thus, for a prespecified $\alpha\in(0,1)$, we can define
\[
E_A=
\begin{cases}
1, & A=\emptyset,\\
\alpha^{-1}\One{p_t\le\alpha}, & A=\{t\},\\
\alpha^{-1}, & |A|\ge 2.
\end{cases}
\]
For any $t\in[n-1]$ and $P\in\Pcal_t$, we have $\E_{\bX\sim P}[E_{\{t\}}]=\alpha^{-1}\P_{\bX\sim P}(p_t\le\alpha)\le 1$. For $|A|\ge 2$, the validity requirement is vacuously satisfied.

For the above construction of intersection e-values, the e-closure certificate in~\eqref{eq:closure} requires
\[
\One{R\cap A\neq\emptyset}\le\alpha E_A
\quad\text{for every }A\subseteq\Acal.
\]
However, by construction, the constraints corresponding to $A=\emptyset$ and $|A|\ge 2$ are always satisfied. Thus, we only need to check
\[
\One{t\in R}\le\One{p_t\le\alpha}
\quad\text{for every }t\in\Acal.
\]
Consequently, the collection of certified reports can equivalently be expressed as
\[
\Rcal_\alpha(\ell_{\rm FWE},E)
=\bigl\{R\subseteq\Acal:
R\subseteq\{t\in\Acal:p_t\le\alpha\}\bigr\}.
\]
A natural secondary objective is to maximize the number of actions taken among the certified reports, or equivalently, to minimize the size of the resulting confidence set. Accordingly, we obtain the report
\[
\widehat R_\alpha=\{t\in\Acal:p_t\le\alpha\},
\]
and, taking its complement, we recover exactly the \conch{} confidence set from \citet{hore2026conformal}:
\[
\widehat C_{1-\alpha}
=\{t\in[n-1]:p_t>\alpha\}.
\]
Therefore, the \conch{} confidence sets can be recovered via our e-closure recipe.
\end{document}